\documentclass[fleqn,usenatbib,useAMS]{mnras}

\usepackage{newtxtext,newtxmath}
\usepackage[T1]{fontenc}
\DeclareRobustCommand{\VAN}[3]{#2}
\let\VANthebibliography\thebibliography
\def\thebibliography{\DeclareRobustCommand{\VAN}[3]{##3}\VANthebibliography}
\usepackage{pdflscape}	
\usepackage{ae,aecompl}

\usepackage{graphicx} 
\graphicspath{{./}{figures/}}
\usepackage{soul} 
\usepackage{todonotes}
\usepackage{lipsum}
\usepackage[dvipsnames]{xcolor} 
\usepackage{mathtools} 
\usepackage{listings} 
\usepackage{enumitem} 

\newcommand{\mosaic}{\mbox{\textsc{mosaic}}}

\newcommand{\pygsm}{\mbox{\textsc{pyGSM}}}

\newcommand{\compas}{\mbox{\textsc{compas}}}

\newcommand{\dmunits}{\,pc\,cm$^{-3}$}
\newcommand{\msun}{\,M$_\odot$}
\newcommand{\kms}{\,km\,s$^{-1}$}

\newcommand{\thirtyseven}{J0040$-$7337}

\newcommand{\psrfortyfive}{PSR\,J0045$-$7319}
\newcommand{\fortyfive}{J0045$-$7319}

\newcommand{\psrfiftyeight}{PSR\,J0058$-$7218}
\newcommand{\fiftyeight}{J0058$-$7218}
\newcommand{\smcmagnetar}{CXOU\,J010043.1$-$721134}
\newcommand{\lmcmagnetar}{SGR\,0526$-$66}

\title[TRAPUM SMC pulsar survey III]{The TRAPUM Small Magellanic Cloud pulsar survey with MeerKAT:\\III. The underlying neutron star population of the SMC}

\author[E. Carli et al.]{\parbox{\textwidth}{
E.~Carli$^{1,2}$,\thanks{E-mail: \href{mailto:emma.carli@outlook.com}{emma.carli@outlook.com}}
Y.~Song$^{1,2}$,
S.~Stevenson$^{1,2}$,
K.~Auchettl$^{2,3}$,
L.~Levin$^{4}$,
A.~Nair$^{1,2}$,
B.~W.~Stappers$^{4}$,
J.~D.~Turner$^{5}$,
M.~Bailes$^{1,2}$,
C.~Flynn$^{1,2}$,
R.~M.~Shannon$^{1,2}$,
R.~P.~Breton$^{4}$,
F.~Calore$^{6}$,
E.~D.~Barr$^{7}$,
M.~Kramer$^{7}$
}
\\ \\ \\
$^{1}$Centre for Astrophysics and Supercomputing, Swinburne University of Technology, Hawthorn VIC 3122, Australia\\
$^{2}$OzGrav: The ARC Center of Excellence for Gravitational Wave Discovery, Hawthorn VIC 3122, Australia\\
$^{3}$School of Physics, The University of Melbourne, VIC 3010, Australia\\
$^{4}$Jodrell Bank Centre for Astrophysics, Department of Physics and Astronomy, The University of Manchester, Manchester M13 9PL, UK \\
$^{5}$INAF, Osservatorio Astronomico di Roma, Via Frascati 33, 00078 Monte Porzio Catone, (RM), Italy \\
$^{6}$LAPTh, CNRS, F-74000 Annecy, France \\
$^{7}$Max-Planck-Institut f\"{u}r Radioastronomie, Auf dem H\"{u}gel 69, D-53121 Bonn, Germany \\
}

\date{Accepted XXX. Received YYY; in original form ZZZ}
\pubyear{\the\year{}}
\begin{document}

\label{firstpage}
\pagerange{\pageref{firstpage}--\pageref{lastpage}}
\maketitle

\begin{abstract}
Exotic transients associated with strongly magnetised, rapidly spinning neutron stars are widely found in distant, star-forming, and low-metallicity galaxies.
To explore how such environments affect neutron star populations,
we simulate the neutron star population of the Small Magellanic Cloud (SMC), a nearby analogue of these more distant galaxies.
We use the rapid binary population synthesis code COMPAS and incorporate the recently expanded radio pulsar sample from the MeerKAT L-band survey.
Our preferred model predicts one neutron star birth every 3–4 kyr in the SMC, in agreement with its supernova rate and resolving  previous overpredictions in the literature.
While observationally, there are no very old Magellanic Cloud rotation-powered pulsars known, we show that this is due to an inability to detect low spin-down energy pulsars at this distance, and that the SMC's young pulsars were born in intense (compared to the Milky Way) episodes of star formation 15--45\,Myr ago.
We find no indication that SMC pulsars are born with stronger magnetic fields or shorter spin periods than Galactic pulsars,
but instead that the SMC's low metallicity leads to higher numbers of emitting pulsars.
We predict that MeerKAT's Ultra High Frequency survey of the SMC will discover 24--52 pulsars, of which 1--3 will be in binaries. The chance of discovering a pulsar-black hole binary in that survey is 16--34\,per cent according to our preferred model.
\end{abstract}



\section{Motivation}
\label{motivation}

Extreme transients such as hydrogen-poor superluminous supernovae (SLSNe), 
    type Ic (stripped) broad-line supernovae (Ic-BL), 
    long-duration gamma-ray bursts, 
    and repeating Fast Radio Bursts (FRBs)  
    have unclear progenitors but have been linked to magnetars, which are young and extremely magnetised neutron stars \citep{Woosley2006,Popov2007,Woosley2010,Wang2017,Bochenek2020b,CHIME2020b,Zhang2025,Chen2026}.
    These extreme transients have been preferentially observed in low-metallicity, star-forming dwarf galaxies \citep{Modjaz2008,Arcavi2010,Lunnan2014,Chen2017,Orum2020,Niu2022,Bhardwaj2025,Caleb2026,Dong2026}, which are  galactic properties that become more common at higher redshifts \citep{Santini2009,Yuan2013,HuertasCompany2016,Asada2023}. 
    These galactic properties are also present in the Small and Large Magellanic Clouds (MCs: SMC and LMC). The MCs are irregular dwarf galaxies that are nearby \citep[50--60\,kpc,][]{Karachentsev2004} and unobstructed by the Milky Way's (MW) Galactic plane. Therefore, they are good targets for observations of their stellar population, which  is used as a nearby template for empirical laws of low-metallicity stellar physics \citep[e.g.][]{Garcia2021}, similar to that of the high-redshift early Universe. The SMC's metallicity is similar to that of dwarf star-forming galaxies at a redshift larger than 3 \citep[e.g.][]{Yuan2013,Sanders2021}. 
    

To investigate the impact of a galaxy's properties on its neutron stars, we first look at the known extragalactic neutron star population. 
Only one\,per cent of the known rotation-powered pulsars and magnetars are extragalactic: these were all found in the Magellanic Clouds \citep{psrcat}.  
There are 17 known in the SMC \citep[]{McConnell1991,Crawford2001,Manchester2006,Titus2019,Carli2024a}, including two high-energy systems not detected as pulsed radio sources \citep[]{Lamb2002,Maitra2021,Carli2022}, and one without a period derivative \citep{Wang2026}. 
In the LMC, there are 50 published \citep{McCulloch1983,Seward1984,McConnell1991,Crawford2001,Manchester2006,Ridley2013,Hisano2022,Wang2022a,Prayag2024,Prayag2026,Sengar2026} of which also two are solely detected in high-energy pulsations  \citep{Marshall1998,Kulkarni2003}, and a large fraction do not have a measured period derivative.
Additionally, 70 accretion-powered X-ray pulsars are known in the SMC \citep[\href{https://www.mpe.mpg.de/heg/SMC}{Online catalogue of}][\href{https://projects.mpe.mpg.de/heg/smc_xmmlp/smc_hmxb_20240626.fits}{26 June 2024 version},  further described in \autoref{properties:ages}]{Haberl2016}, and 27 in the LMC \citep{Haberl2023b}.
These High-Mass X-ray Binary (HMXB) pulsars have also been found in a handful of more distant galaxies, the furthest detected being in NGC\,5907 \citep[17\,Mpc,][]{Israel2017}; though with only one object per galaxy.
There are also a few confirmed Low-Mass X-ray Binaries (LMXBs) known outside of our Galaxy, specifically in the LMC and Andromeda \citep{Esposito2016,RodriguezCastillo2018,Agrawal2020}.
Transient detections are extending the characterised neutron star (NS) sample to further distances than the MCs, but with a limited range of properties measured with confidence. Outside the MCs, extragalactic NS masses in binary systems have been determined through detections of NS mergers \citep{multimessenger,Abbott2021} and HMXBs \citep[e.g.][]{Falanga2015}. Distant magnetars and LMXBs have also been identified through X-ray bursts \citep[e.g.][]{PastorMarazuela2020,Haberl2023a,Trigg2024,Mereghetti2024}.
Therefore, collectively, the Magellanic Cloud pulsars described above represent the best characterised extragalactic neutron star sample. Their spin periods are reliably measured, regardless of whether they are accretion or rotation-powered. Other properties, such as spin period derivatives, NS mass, age, magnetic field strength, and binary parameters, can also be measured or estimated for some systems.

Once a sufficiently large sample of extragalactic neutron stars has been assembled, it becomes possible to investigate how host galaxy properties influence neutron star populations, providing a valuable comparison with the Milky Way. 
In this paper, we study the whole neutron star population of the SMC, motivated by our TRAPUM (TRAnsients and PUlsars with MeerKAT) radio survey of \citet{Carli2024a}, which doubled the number of known radio pulsars in the galaxy. The large distances to the MCs mean that only the most luminous rotation-powered pulsars can currently be detected: studies that rely only on rotation-powered pulsars remain limited by small-number statistics. Therefore, we also take into account the SMC's known supernova remnants, HMXBs, and massive stars. 
We take a first look at the properties of the known NS population in the SMC in \autoref{properties}, highlighting its differences with that of the MW and LMC.
In \autoref{SMC-properties-impact-litreview}, we review how the SMC’s low metallicity and recent star formation may influence its neutron star population, more strongly than in the MW or LMC. From this review, we identify a set of open questions to address in our simulations, listed in \autoref{questions}.
In \autoref{surveys}, we compare the radio surveys that constituted some of the known SMC NS population sample with a focus on their biases.
Then, in \autoref{previous-pop-simulations}, we describe the SMC NS population syntheses in the literature.  We propose our own population synthesis through rapid binary stellar evolution with \compas{} \citep{COMPAS-I} in \autoref{COMPAS}.  Finally, we conclude our paper (\autoref{conclusion}) by providing answers to the questions of \autoref{questions} on the impact of galactic properties on a NS population through the lens of the SMC.

\section{The properties of the known SMC neutron star population}
\label{properties}

In this section, we highlight the peculiarities of the SMC's neutron star population compared to the MW and/or LMC, which we attempt to replicate in our simulations (\autoref{COMPAS}).
We summarise the known (published) population numbers of some objects of interest to neutron star studies in the SMC, LMC and MW in \autoref{tab:ratios}. The first property that we note as a possible difference to the MW pulsars is that the radio fluxes of the SMC and LMC pulsars are highly variable (factors of 10 are reported in section 4.3 of \citealt{Johnston2021} and 4.4 of \citealt{Carli2024b}). This may be due to a form of far-field, large scale scintillation in a wide radio frequency band regime.
However, the luminosity law of the MCs has been found to be no different to that of the MW's, despite both having large distance uncertainties \citep{Ridley2013,Sengar2026}.

\subsection{Ages}
\label{properties:ages}

\begin{figure*}
\centering
\includegraphics[width=0.5\linewidth]{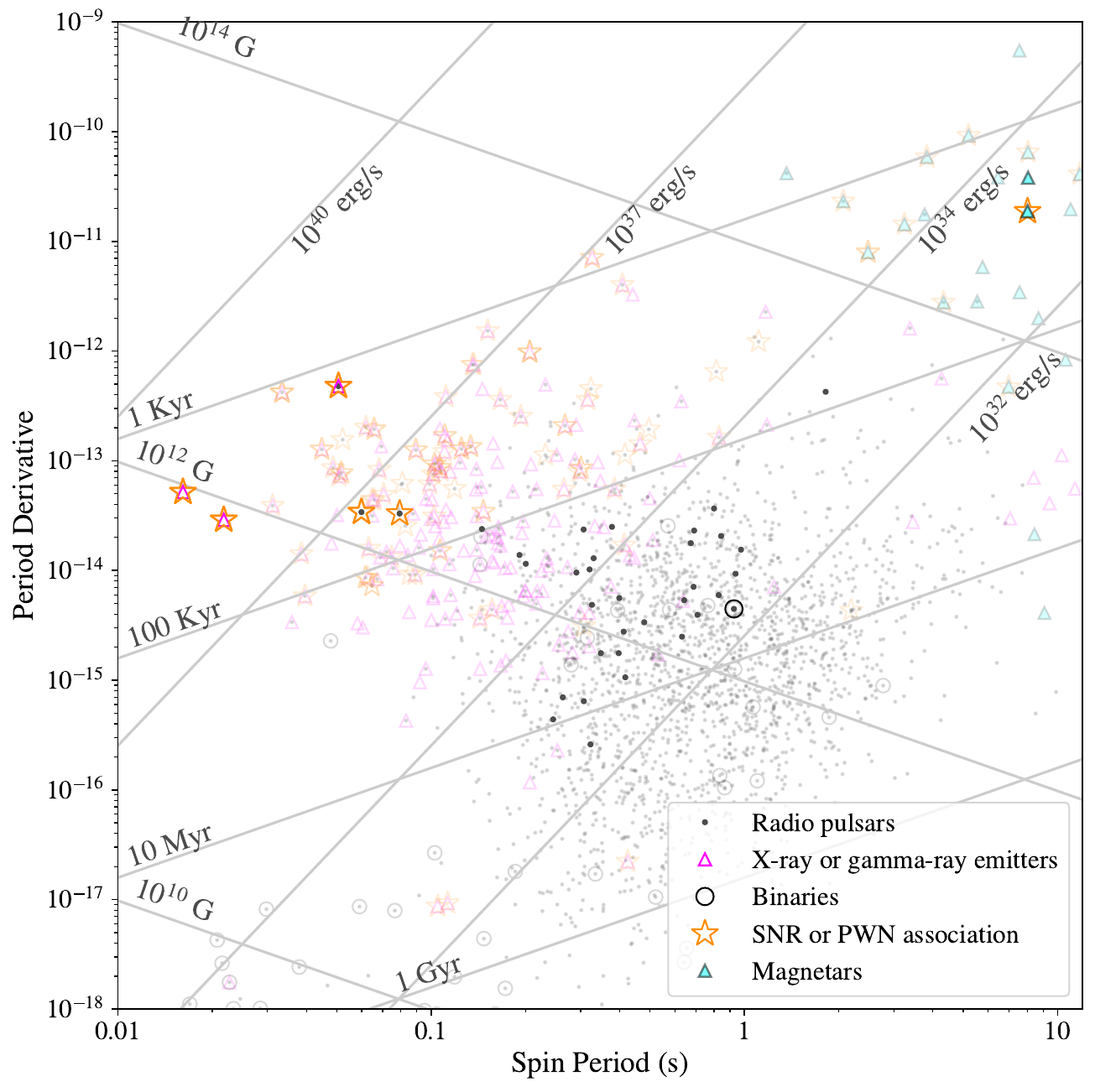}
\caption{The rotation and magnetic-field powered pulsars' $P$-$\dot{P}$ distribution for the Milky Way (faint markers) and the Magellanic Clouds made using the ATNF pulsar catalogue version 2.8.0 using \texttt{psrqpy} \protect\citep{psrqpy}. Pulsars with a Globular Cluster association are not included, and the millisecond pulsar section of the diagram is not shown as there are none known outside the Milky Way. All the radio pulsars without a period derivative measurement are not included in this plot. We have added the discoveries from \protect\cite{Prayag2026}, the LMC magnetar, and the (privately communicated) timing solution of the LMC discovery from \protect\cite{Wang2022a}, which has the lowest period derivative.}
\label{fig:ppdot}

\end{figure*}



We plot the known period and period derivatives of the Magellanic Cloud rotation-powered pulsars and magnetars in \autoref{fig:ppdot}. By inspection, we note that their distribution cannot be drawn from the Milky Way one: old or low spin-down pulsars are missing. Indeed, there are no known MC pulsars with a characteristic age greater than about 20\,Myr. We plot the SMC pulsars without the LMC ones later in \autoref{COMPAS:results:preferred-model}.  Interestingly, the SMC hosts a comparable  number of known pulsar wind nebulae, young pulsars and magnetars as the ten times more massive LMC (for similar observational biases), as seen in \autoref{tab:ratios}. This could be due to the SMC having a similar star formation rate to the LMC 40--60\,Myr ago (see \autoref{intro:sf}), but we caution that a large fraction of the known LMC pulsars do not yet have a measured period derivative.  

HMXBs  are compact objects accreting 
from their  high-mass star companion (evolved supergiant or critically rotating Be star).
In most cases, the compact object is a neutron star, though it can also be a black hole or a white dwarf.
This NS is confirmed when a periodic X-ray pulse due to the NS rotation is detected, 
and the object is termed an accretion-powered pulsar \citep[see][]{Fornasini2024}.
Combining accretion, rotation and magnetically powered pulsars, which are just various evolutionary phases of neutron stars, we obtain a more complete view of the detected neutron star population. For example, the only published extragalactic rotation-powered pulsar in a binary system, \psrfortyfive{} in the SMC, has a B star companion, and is thought to be a HMXB progenitor system \citep[i.e., it may become one when the companion star enters its supergiant phase:][]{Kaspi1994}.  
While only the brightest rotation-powered MC pulsars can be detected, most HMXBs in the SMC are bright enough to be detectable as point X-ray sources in surveys, even when quiescent (\citealt{Shtykovskiy2005}, \citealt{Raman2023}, and see Figure 4 of \citealt{Liu2023}).

It is  difficult to estimate the ages of the SMC NSs in HMXBs from stellar evolution due to the variety of possible evolutionary scenarios: they can span a few thousand years to a few tens of Myr, though the age of the formation of the massive binary star system can be determined with star formation episodes. For the SMC, \protect\cite{Antoniou2010} finds that the ages of the companions of these NSs range from 15 to 85\,Myr, peaking at  the 40\,Myr star formation event \citep[see \autoref{intro:sf}, confirmed in][]{Antoniou2019}. However, SXP\,1062 and 1323 \citep{Gvaramadze2019,Haberl2012c} are unusual HMXBs in the SMC where a supernova remnant shell is the testimonial of the accreting pulsar’s recent birth just a few tens of kyr ago (\autoref{tab:ratios}, \citealt{Kostina2017}).

\subsection{Magnetic field}
\label{properties:Bfields}

\begin{figure}
\centering
\includegraphics[width=\linewidth]{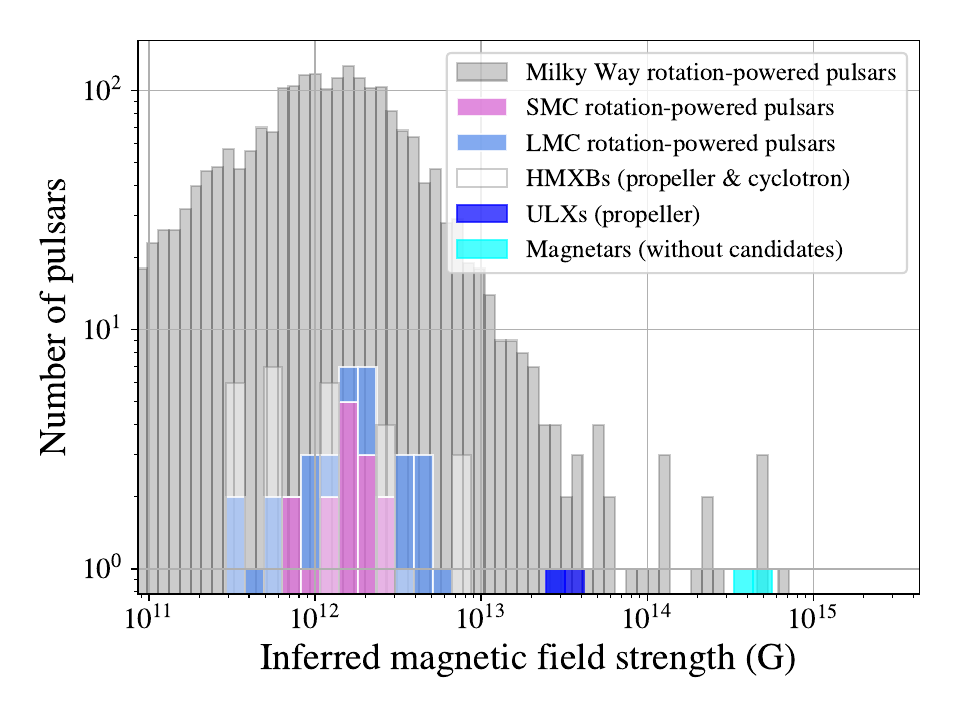}
\caption{Magnetic field measurements for the neutron stars in the SMC and LMC, as well as the rotation-powered spin-down surface magnetic field distribution for the MW pulsars from the ATNF Pulsar Catalogue version 2.6.1 queried with \texttt{psrqpy}. We have added the discoveries from \protect\cite{Prayag2026}, the LMC magnetar, and the (privately communicated) characteristic magnetic field of the LMC discovery from \protect\cite{Wang2022a}, which is the lowest one.  Millisecond pulsars (which we take as ages above 100\,Myr and/or periods below 16\,ms) are ignored due to the characteristic magnetic field estimation breaking down with accretion spin-up. Only the radio pulsars with a period derivative measurement are included in this plot. The histograms are stacked. The ULX propeller B field measurements are from \protect\cite{Tsygankov2017} for SMC X-3  and \protect\cite{Chandra2025} for RX\,J0209.6$-$7427. Most of the HMXB measurements are from propeller modelling (5 levels) from \protect\cite{Christodoulou2017}. There are also three direct measurements using cyclotron lines from \protect\cite{Dangal2026} for SMC X-1, \protect\cite{Maitra2018} for SXP\,15.3, and \protect\cite{Tobrej2025} for SMC X-2.}
\label{fig:known_B_fields}
\end{figure}

The characteristic surface magnetic fields inferred from the period and period derivative of the SMC rotation-powered radio pulsars does not seem to differ noticeably from the LMC and non-recycled MW pulsars (see \autoref{fig:known_B_fields}).
The surface magnetic field of the NSs in HMXBs
can be determined via cyclotron lines in the X-ray spectra or modelling of the propeller phase\footnote{This is when the accretion is initially `rejected' by the magnetised NS \citep[see e.g.][]{Christodoulou2016} and causes a strong spin-down which can slow down the NS to hundreds of seconds.}. The latter can decrease the NSs' magnetic field by a factor of about 3, but remains a good estimate of its original order-of-magnitude magnetic field.
We plot these measurements in \autoref{fig:known_B_fields}, and note that the (normal luminosity) SMC HMXBs' magnetic fields are also comparable to the Milky Way's \citep{Christodoulou2019}.  However, HMXBs detected as ultraluminous X-ray sources (ULXs) have been suggested as accreting magnetars \citep{Chen2021StudyingTorques,Tong2019}, though this is debated \citep{King2019}. They are detected in the SMC, namely as SMC\,X-3  \citep{Tsygankov2017} and  RX\,J0209.6$-$7427 \citep{Chandra2025}.  Interestingly, a known repeating FRB was proposed to be originating from such a magnetar-Be star binary \citep{wang2022b}, suggesting a potential BeXRB channel for repeating FRBs (\autoref{motivation}) that is enhanced in the SMC (as explained in \autoref{intro:metallicity}). None is known in the LMC or MW.

While the SMC HMXB population only suggests the presence of extremely magnetised NSs, their existence is confirmed via the direct detection of  magnetars. 
 The SMC and LMC both host a known magnetar, as well as two and one magnetar candidates respectively (see \autoref{tab:ratios}) with large inferred magnetic fields. For similar observational biases and star formation (\autoref{intro:sf}), it could be expected that the LMC hosts about the same number of known magnetars and candidates as the SMC (see \autoref{intro:birth:magnetars}), though the SMC's galactic properties could also have favoured their formation in the SMC (see sections \ref{motivation}, \ref{intro:metallicity}, and \ref{intro:birth:magnetars}). Some MW magnetars have X-ray luminosities lower \citep{magnetarcat}  than the limiting point source luminosity of \textit{XMM-Newton} and \textit{Chandra} (around 10$^{33}$erg\,s$^{-1}$ for the MCs, \citealt{Haberl2012b}), meaning that the magnetar population (beaming in the Earth's direction) in the MCs is likely incomplete for quiescent, low-luminosity sources.
We are not able to include magnetars in our population simulation (\autoref{COMPAS}), but we attempt to constrain the birth magnetic field distribution of the SMC radio pulsars based on the aforementioned hints that a population of strongly magnetised NSs is hosted in the MCs.

\subsection{Kicks}
\label{properties:kicks}

 Individual NS kicks can be worked out geometrically from their position relative to their SNRs. For example, PSRs \fiftyeight{} and \thirtyseven{} have a 600 and 800\kms{} inferred birth kick velocity \citep{Maitra2021,Carli2024b,Alsaberi2019}. The new, circular MCSNR\,J0100$-$7211 has an average diameter of 66\,pc \citep{Cotton2024}, and the associated magnetar \smcmagnetar{} is about 9\arcsec{} from its centre, giving an approximate\footnote{Assuming a distance to the SMC of 60\,kpc, and the age of the magnetar to be 7\,kyr, which is uncertain.} kick velocity of about 400\kms{}. Therefore, the rotation and magnetic-field powered SMC pulsars are within the expected Galactic distribution of young pulsar CC kicks, though on the high end \citep{Verbunt2017}. This may be linked to the high SNR explosion energies in the SMC (described in \autoref{intro:birth:SNRs}).
Interestingly for the two SMC HMXBs in confirmed SNRs, SXP\,1062 has travelled a similar distance as \smcmagnetar{} from the centre of its remnant \citep{Haberl2012c}, also indicating a large systemic kick; while SXP\,1323 has a more moderate (but still consistent with CC) kick at around 75\kms \citep{Gvaramadze2019}. The kick velocity distribution of the general SMC HMXB population is low, which we detail in \autoref{intro:birth:kicks}.

The eccentricities of binary systems with a NS may also hint at the amplitude of the kick the NS received at birth. At low metallicity, NS birth kicks may be pushed to both extremes (\autoref{SMC-properties-impact-litreview}).  Only a handful of eccentricities have been measured for accretion-powered X-ray pulsars in the SMC \citep{Haberl2016,Coe2015a}, but they are moderate, around 0.2--0.4, except for (the only supergiant) SMC\,X-2 which has a very low eccentricity of 0.07  \citep{Townsend2011}, inferring small birth kicks which may be enhanced a low metallicity (\autoref{intro:birth:kicks}). On the other hand, \psrfortyfive{}  (a HMXB progenitor and the only known extragalactic binary rotation-powered pulsar) has a high eccentricity of 0.8 \citep{Kaspi1994} and a large inferred birth kick \citep{Kaspi1996}.

\subsection{Spatial distribution}
\label{properties:spatial}

The SMC is an irregular galaxy that contains distinct stellar populations, gas components, and metallicities \citep{Murray2024}.
Often simplified to a plane shape, it has a depth comparable to its projected size on the sky \citep{Tatton2021}. The actively disturbed and lower-metallicity SMC Wing (\autoref{intro:sf}), while it has a low stellar density compared to the main bar \citep[e.g.][]{JimenezArranz2023}, contains a fairly high density of neutral gas \citep{McClure-Griffiths2018}, young stars \citep{Shenar2024}, HMXBs \citep{Haberl2016} and SNRs \citep{Cotton2024}.

\begin{figure*}
\includegraphics[width=0.95\textwidth]{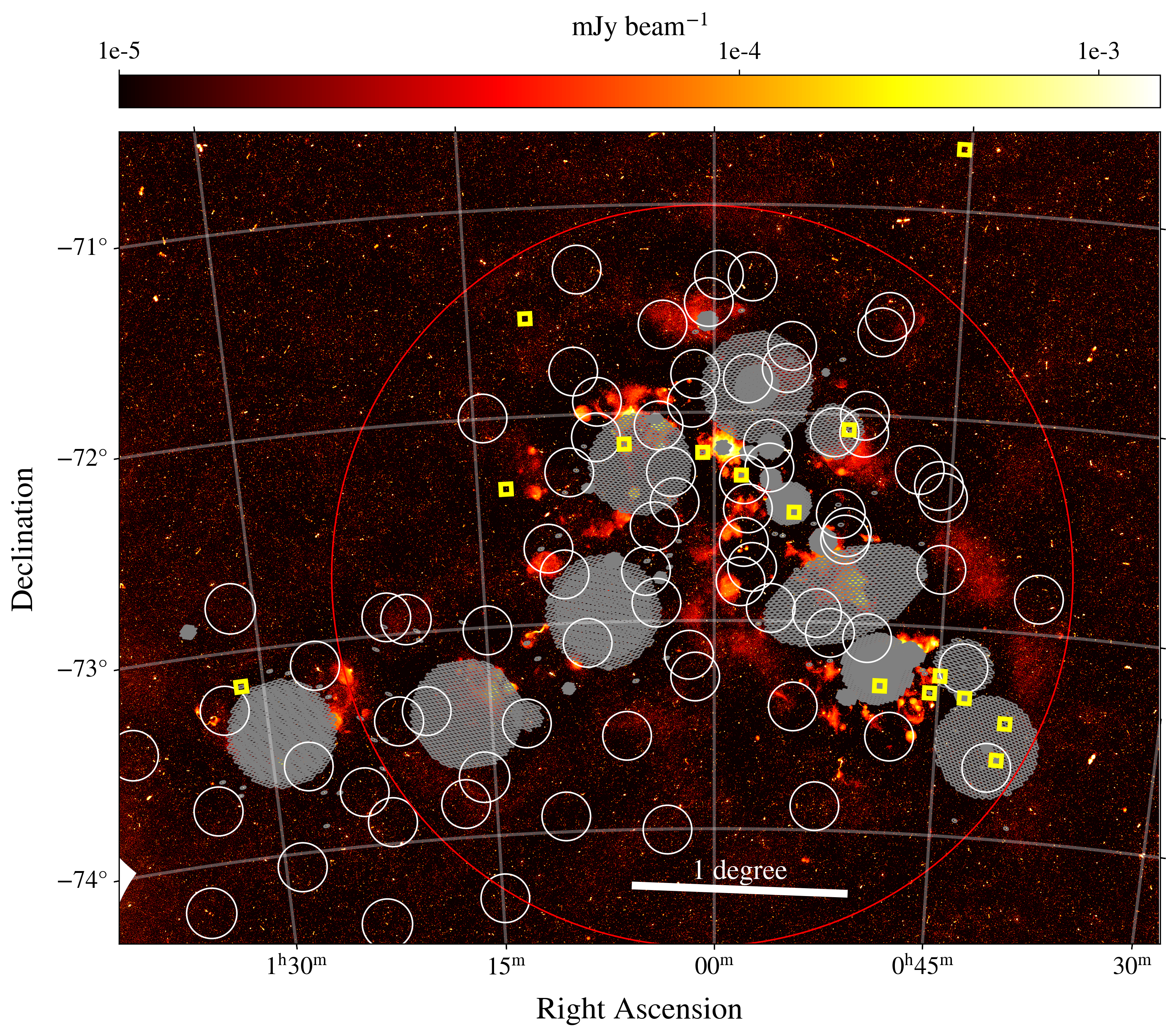}
\caption{The \protect\cite{Cotton2024} MeerKAT UHF radio continuum image of the SMC is displayed with a logarithmic colour scale. The MeerKAT coherent beams of the \protect\cite{Carli2024a} survey are shown as small grey ellipses (in tilings) and the Murriyang beams of the \protect\cite{Titus2019} survey as  white circles. Known SMC rotation pulsars and magnetars are represented by yellow squares. The \protect\cite{Manchester2006} beam tilings cover the entire area and out of the figure. A  10 square degree area disk we use to approximate the SMC's two-dimensional sky projection is shown in red.} 
\label{fig:spatial-distribution}
\end{figure*}

The strongest regions of star formation were concentrated around the main body (or `bar') of the SMC in the last Gyr but  have started extending to the outskirts in the last few tens of Myr according to \cite{Harris2004}, such as the SMC Wing and the Magellanic bridge, which are moving towards the LMC \citep{Oey2018}.
We show in \autoref{fig:spatial-distribution} that the currently known SMC rotation-powered pulsars and magnetars are present in the main body, Wing and outskirts of the galaxy. For this small sample, we do not find an obvious correlation between their dispersion measure and the total gas content along the line of sight \citep{McClure-Griffiths2018}, suggesting that the pulsars are located at varying distances. Their location broadly correlates with the 40\,Myr SFH episode's spatial distribution which is depicted in Figure  6 of \cite{Harris2004} and that of the HMXBs, though their natal kicks can displace them from their birth site in both cases \citep{Bodaghee2021}.
However, one pulsar, PSR\,J0045$-$7042, would have needed a birth kick of over 1500\kms{} to reach its location about 6 (projected) kpc away from the main bar in its characteristic lifetime of 4\,Myr. Instead, it was possibly formed in the SMC's outskirts  which is where star formation has been extending to less than 40\,Myr ago \citep{Harris2004}. Similarly, the magnetar \smcmagnetar{} is also located in the SMC's outskirts and this may indicate a short-lived massive progenitor (\autoref{intro:birth:SNRs}). We note the small overdensity of pulsars near the bottom of the bar are near, but not strictly in the region of the SMC with the highest stellar density. Like the HMXBs, we do not expect most pulsars to be located in the lower metallicity Wing, as the star formation there is either too recent or weaker than in the bar (references in \autoref{intro:sf}).  When there is a large enough sample, a correlation of pulsar and SFH locations may potentially help constrain their birth kicks and progenitor formation times (as it was done for the HMXBs in \citealt{Bodaghee2021} and SNRS in \citealt{Auchettl2019}). 

Due to the spatial complexity of the SMC, we simplify the NSs' distribution to a uniform one over a   10 square degree area disk (1.9\,kpc projected radius), which we plot over \autoref{fig:spatial-distribution}.
We also overlay the \cite{Carli2024a} and \cite{Titus2019} rotation-powered radio pulsar survey coverages (the \citealt{Manchester2006} covers the entire figure).

    \begin{landscape}
    \begin{table}
    	\caption{Known population numbers of some objects of interest to neutron star studies in the Magellanic Clouds and the Milky Way.     
    }
    	\label{tab:ratios}
    
    \resizebox{\linewidth}{!}{
    \

    \begin{tabular}{ccccc}
                                                                                                    & \textbf{SMC}                                                                         & \textbf{LMC}                                                       & \textbf{MW}                                                                                                                                            & \textbf{Notes}                                                                                                                                                                                                                              \\ \hline
\textbf{\begin{tabular}[c]{@{}c@{}}Approximate stellar mass\\ (in SMC masses)\end{tabular}}         & 1                                                                                    & 10                                                                 & 100                                                                                                                                                    &                                                                                                                                                                                                                                             \\ \hline
\textbf{Globular clusters}                                                                          & \begin{tabular}[c]{@{}c@{}}1\\ \cite{Gascoigne1981}\end{tabular}                       & \begin{tabular}[c]{@{}c@{}}20\\ See \cite{Piatti2020}\end{tabular} & \begin{tabular}[c]{@{}c@{}}151\\ See \cite{Vasiliev2019}\end{tabular}                                                                                  &                                                                                                                                                                                                                                             \\ \hline
\textbf{Rotation and magnetic-field powered pulsars}                                                              & 17                                                                                   & 50                                                                 & 3689                                                                                                                                                   & ATNF Pulsar Catalogue version 2.6.1                                                                                                                                                                                                         \\ \hline
\textbf{Supernova remnants}                                                                         & \begin{tabular}[c]{@{}c@{}}24\\ \cite{Maggi2019},\\ \cite{Auchettl2019},\\ \cite{Cotton2024}\end{tabular}   & \begin{tabular}[c]{@{}c@{}}73\\ \cite{Bozzetto2022a}\end{tabular}  & \begin{tabular}[c]{@{}c@{}}300--400\\  \cite{Green2025,Ferrand2012}\end{tabular}         &    \begin{tabular}[c]{@{}c@{}} \href{https://www.mrao.cam.ac.uk/surveys/snrs/}{Green catalogue} \\ \href{http://snrcat.physics.umanitoba.ca/SNRtable.php}{SNRcat}\end{tabular}                                                                                                                                                                                                                                                  \\ \hline
\textbf{\begin{tabular}[c]{@{}c@{}}Rotation-powered pulsars in\\ supernova remnants\end{tabular}}                    & 3                                                                                    & 2                                                                  & 54                                                                                                                                                     & ATNF Pulsar Catalogue version 2.6.1                                                                                                                                        \\ \hline
\textbf{Pulsar wind nebulae}                                                                        & 3                                                                                    & 5                                                                  & \begin{tabular}[c]{@{}c@{}}105\\ \href{http://snrcat.physics.umanitoba.ca/}{Online catalogue} \\ of \cite{Ferrand2012}\end{tabular}                    &           Includes candidate and bow shock                                                                                                                                                                                                                                   \\ \hline
\textbf{Young radio pulsars}                                                                        & 2                                                                                    & 2                 & 140                                                                                                                                                    & \begin{tabular}[c]{@{}c@{}}Characteristic age below 100\,kyr\\ ATNF Pulsar Catalogue version 2.6.1\end{tabular}                                                                                                                             \\ \hline
\textbf{\begin{tabular}[c]{@{}c@{}}Young high-energy only \\ rotation-powered pulsars\end{tabular}} & \begin{tabular}[c]{@{}c@{}}1\\ (\psrfiftyeight{})\end{tabular}                       & \begin{tabular}[c]{@{}c@{}}1\\ (PSR\,J0537$-$6910)\end{tabular}    & 20                                                                                                                                                     & \begin{tabular}[c]{@{}c@{}}Characteristic age below 100\,kyr\\ ATNF Pulsar Catalogue version 2.6.1\end{tabular}                                                                                                                             \\ \hline
\textbf{Magnetars}                                                                                  & \begin{tabular}[c]{@{}c@{}}1 \\ (\smcmagnetar{})\end{tabular}                        & \begin{tabular}[c]{@{}c@{}}1 \\ (\lmcmagnetar{})\end{tabular}      & 22                                                                                                                                                     & \begin{tabular}[c]{@{}c@{}}\href{http://www.physics.mcgill.ca/~pulsar/magnetar/main.html}{Online catalogue}\\ of \cite{magnetarcat}\end{tabular}                                                                                            \\ \hline
\textbf{Magnetar candidates}                                                                        & \begin{tabular}[c]{@{}c@{}}2\\ \citep{Chen2021StudyingTorques,Tong2019}\end{tabular} & \begin{tabular}[c]{@{}c@{}}1\\ \citep{Imbrogno2023}\end{tabular} & \begin{tabular}[c]{@{}c@{}}6\\ \cite{magnetarcat}\end{tabular}                                                                                         &                                                                                                                                                                                                                                             \\ \hline
\textbf{HMXB pulsars}                                                                               & 70                                                                                   & \begin{tabular}[c]{@{}c@{}}27\\ \cite{Haberl2023b}\end{tabular}       & \begin{tabular}[c]{@{}c@{}}98\\ \href{https://binary-revolution.github.io/HMXBwebcat/index.html}{Online catalogue}\\ of \cite{Fortin2023}\end{tabular} & \begin{tabular}[c]{@{}c@{}}SMC: Most recent discovery \cite{Coe2023},\\ last catalogue \cite{Haberl2016}\\ \href{https://projects.mpe.mpg.de/heg/smc_xmmlp/smc_hmxb_20240626.fits}{Online version}\\ See \autoref{properties:ages}\end{tabular} \\ \hline
\textbf{HMXBs (including candidates)}                                                               & 154                                                                                  & $\simeq$60                                                         & 164                                                                                                                                                    & References as above                                                                                                                                                                                                                         \\ \hline
\end{tabular}

    }

\end{table}
\end{landscape}

\section{The potential impact of SMC properties on its neutron star population}
\label{SMC-properties-impact-litreview}

  \subsection{Star formation}
  \label{intro:sf}

The SMC, LMC and MW all experienced  star formation recent enough to produce currently emitting pulsars.
Massive star evolution determines when compact remnants form after a star formation event. The lifetime of a pulsar progenitor can span a few Myr for the most massive (O-type) stars, to several tens of Myr for B stars \citep[see][]{ssebook}, although low metallicity can increase their lifetime (see next section). After the formation of a rotation-powered pulsar, their spin-down governs their emitting lifetime, which believed to be less than 100\,Myr \citep{stappersbook}.
Considering that the MCs's and the MW's latest star formation peaks were less than $\mathcal{O}(100)$\,Myr ago, these galaxies are expected to host, and actively form, radio-emitting rotation-powered pulsars. In comparison, the Sagittarius Dwarf Spheroidal galaxy is the nearest galaxy to the Milky Way, and its youngest (significant) stellar population is 2\,Gyr old \citep{Siegel2007}. Therefore it is not likely to host emitting rotation-powered pulsars (though it could host recycled pulsars: Gebauer-Werner et al., in prep).

The MCs's recent star formation history is more bursty than the MW's.  
The star formation peaks of the MCs are thought to be due to their disturbed dynamics as satellite galaxies of the Milky Way \citep[see][and references therein]{Nidever2017}, as well as dynamical interactions with each other: simultaneous star formation peaks strengthen this hypothesis \citep[e.g.][]{Harris2009,Massana2022}. Supernovae (SNe) can also trigger more disturbances \citep{Vasiliev2022}.
This is common in dwarf galaxies \citep{Tolstoy2009}. The SMC's star formation is particularly enhanced, being more affected by these disturbances than the LMC due to its lower mass \citep{Weisz2013}. 

Indeed, the SMC has had a surprisingly high recent star formation rate (SFR) relative to its stellar mass.
The order of magnitude stellar masses of the SMC and LMC are  $10^{8}$ and $10^{9}$\msun{}  respectively, while the Milky Way's is  $10^{10}$\msun{} \citep[and references therein]{Besla2015}. While the SMC is ten times lighter than the LMC, their star formation rates have been similar in the last 150\,Myr, meaning that  the specific (i.e. per unit galaxy mass) SFR of the SMC is nearly ten times larger than the LMC's, though star formation history (SFH) analyses of the MCs are subject to important uncertainties and caveats such as simplifying the galaxies' structure as two-dimensional \citep[e.g.][]{Murray2024}. 
The most recent star formation peak was around a few to 10\,Myr ago for all three galaxies. The average total star formation rate at this time in the LMC was just under 0.4\msun{}\,yr$^{-1}$ \citep{Harris2009,Mazzi2021},  a tenth of the corresponding MW value (about 4\msun{}\,yr$^{-1}$, \citealt{Zari2023}), which is consistent with them having the same specific star formation rate.
However, the average SMC total star formation rate at this time (around 0.1--0.3\msun{}\,yr$^{-1}$  depending on the analysis and the time bin size: \citealt{Harris2004,Rubele2015,Rubele2018} and see \autoref{fig:sfh}) was similar to the LMC's.
Moving back in time, the next star formation peak for the SMC was around 20--60\,Myr ago and had a similar rate as the previous peak \citep{Harris2004,Indu2011}. The LMC had a comparable SF rate at that time \citep{Harris2009,Mazzi2021}.
Around 60 to 150\,Myr ago, the MCs star formation rates were lower at about  0.1\msun{}\,yr$^{-1}$ \citep{Harris2004,Rubele2018,Harris2009,Mazzi2021}. The Milky Way had a more stable rate of about 1\msun{}\,yr$^{-1}$ \citep{Zari2023} for lookback times of 10--150\,Myr.

Overall, the recent star formation history of the SMC may determine the expected formation rate, number, ages, and spatial distribution (\autoref{properties:spatial}) of its emitting neutron stars. One could suppose the MC's younger NS population presented in \autoref{properties:ages} is due to the peak in SF in the MCs 20--60\,Myr ago that the MW has not experienced.  We  employ SFH in our simulations to test its effects on the neutron star population of the SMC and test this hypothesis (\autoref{questions}).


 \subsection{Metallicity}
 \label{intro:metallicity}

The metallicity of the MCs is significantly lower than our Galaxy's: the SMC's metallicity is about 20\,per cent that of the MW (or $Z_\text{SMC}\simeq0.004$) while for the LMC it is 50\,per cent (\citealt{Luck1998} and e.g. \citealt{Hayden2014}). Low metallicity may affect the number, properties, binary fraction, and formation timescales of neutron stars and hence the observable pulsar population in the Magellanic Clouds.
Low metallicity is typical of low-mass galaxies today, as they are unable to retain the metals produced in massive stars when they are expelled in supernovae and stellar winds \citep[e.g.][]{Tremonti2004} and tidally stripped through large-scale galactic dynamics \citep[][and references therein]{Williamson2016}.  

In this study, we are interested in massive stars as they are the progenitors of NSs and BHs. 
Massive stars are detected from the main bar to the outskirts of the SMC, and as far as the Magellanic bridge \citep{BerniniPeron2024,Ramachandran2021}. The outskirts of the SMC are most densely populated with massive stars \citep{Shenar2024}, and these are the areas with the most recent star formation and lowest metallicity \citep{Lah2024}.
Indeed, low-metallicity environments can theoretically more readily form high-mass stars \citep{Bromm1999,Chon2021}:
this has  been tentatively observed  in the SMC \citep{Tokuda2025,Chen2023} and can modify its Initial Mass Function (IMF), though the current stellar population is also dependent on star formation history.
The IMF of the SMC is still uncertain \cite[][and references therein]{Tokuda2025}. We note that near the SMC supernova remnants, \cite{Auchettl2019} find a more top-heavy (more massive stars) progenitor distribution than in higher metallicity galaxies, with the number of stars scaling with their mass by an exponent of about $-1.84$, though too uncertain to be significantly different from the simple Kroupa/Salpeter IMF that has an exponent of $-2.35$ at high stellar masses \citep[see][]{Bastian2010}. In the 30 Doradus star forming region of the LMC (which has a slightly lower metallicity than the average for that galaxy, but still higher than the SMC's), this exponent was found to be $-1.90^{-0.26}_{+0.37}$ \citep{Schneider2018}, which is again marginally more top-heavy than the Salpeter relation. In large samples of old, quiescent, massive galaxies (close to Solar metallicity), a strong correlation between top-heavy IMFs and metallicity has been observed \citep{MartinNavarro2015}.
Overall, a top-heavy IMF  can mean more compact objects, but also shift the progenitor population towards more massive stars that can form black holes rather than neutron stars. To better understand this, we test the effect of the IMF on the number of neutron stars in our simulations.


Separately, low metallicity also decreases stellar mass-loss rates through line-driven winds and results in a more massive stellar core at collapse (\citealt{Heger2003} and \citealt{Ibeling2013} show this for single stars). 
Indeed, the weak winds of the massive stars of the SMC have been directly measured to be lower than the LMC's and related to their metallicity difference \citep[see Figure 15 of][]{Ramachandran2019}. The ratio of neutron stars to black holes (BHs) formed is influenced by this weak-wind evolution and the IMF of SF episodes. For single massive stars, lower metallicity results in more BHs being formed than at Solar metallicity (up to about a 40\,per cent increase for a `metal-free' case), though NSs remain the dominant compact object formed \citep[see Figure 5 of][]{Heger2003}. The evolution of massive binary stars at low metallicity is much more complex and still not completely understood \citep[see][]{Shenar2024,Lehmer2024,Xu2025}, and there is no such straightforward relationship. Therefore, simulations such as ours are necessary to explore the ratio of NS to BHs formed by massive stars in binaries for the SMC metallicity and IMF, which influences the detectable population of SMC NSs.

Binarity is indeed important for this study, because most massive stars are born in binaries \citep[e.g.][]{Moe2017}. It has been shown that binaries are more common in the low-metallicity SMC with about 80\,per cent of early B-type stars in binaries with orbital periods of less than about 10 years,
compared to about 50\,per cent in the LMC and MW \citep[see Figure 14 of ][and references therein]{Villasenor2025}. This confirms the theoretical prediction that low metallicity increases binary fraction and decreases orbital separation \citep{Machida2009} due to reduced binary widening (from reduced wind mass loss), at least for NS progenitors (this dependence is not detected in O stars: \citealt{Sana2025}). The multiplicity fraction increases even more for wider orbits  \citep[e.g.][]{Kobulnicky2007,Sana2014}. This is taken into account in our simulations.

The fraction of binary interactions varies in a non-linear fashion with metallicity, as it depends on several aspects such as stellar radii \citep{Romagnolo2023},
binary separation \citep{Postnov2014}, and stellar mass \citep{HovisAfflerbach2025}.
In these interactions, the hydrogen envelope of one star can be removed (so-called `stripping'), resulting in different physics and supernovae \citep{Schneider2020}. \cite{HovisAfflerbach2025} show that stripping is independent of metallicity (for an amount of mass stripped less than 5\msun{}), while \cite{Klencki2020} and \cite{Dutta2024} show differentiated effects for stellar populations at SMC or MW metallicity. 
Stripped stars have been observed in the MCs \citep{Schootemeijer2018,Drout2023,Ramachandran2023}, but stripped core-collapse supernovae are observationally less common in low-metallicity galaxies \citep[][Figure 6]{Boissier2009}. We test the importance of binary interactions on the SMC neutron star population in our simulations.
Unlike binary black holes (BBHs),
double neutron star (DNS) formation does not seem to depend strongly on metallicity, due to a combination of factors involving their different formation channels \citep{Tauris2015,Tauris2017,Giacobbo2018,vanSon2025,Xu2025}.
NS-BH binaries are however expected to be most efficiently formed at SMC metallicity, which we test in our simulation. This is in part because natal kicks are less likely to unbind the binary if the cores are heavier and the binary tighter \citep[][and references therein]{vanSon2025}. 

Low metallicity also increases a stellar population's rotational velocity due to reduced mass loss, and binary interactions \citep{Zapartas2017}. This has been directly observed in the MCs, where the distribution of rotational velocities of B stars peaks at 175\kms{} for the SMC, while it is 100\kms{} for the LMC and MW \citep{Hunter2008}. Indeed, there are  half as many candidate Be stars (B stars that are spinning near their break-up limit, forming a disk) in the SMC than in the (ten times more massive and higher metallicity) LMC \citep{Sabogal2005}, where they also rotate less rapidly \citep{Martayan2007}. SMC Be stars also occur at a much higher frequency than in the Milky Way \citep{Lamb2016}. It is possible that fast rotating massive stars produce slightly faster spinning NSs\footnote{\cite{Heger2005} show that  a 15\msun{} star rotating at 200\kms{} will produce a NS with a period shorter by about 1\,ms than if the star was spinning 100\kms{} slower.}, though birth kicks (see \autoref{intro:birth:kicks}) and supernova fallback \citep{Janka2022} could majorly influence this process. We explore the possibility that SMC NSs have a different birth period distribution than the MW in our simulations. 

Rapid rotation increases chemical mixing and thus the availability of fusion elements \citep{Maeder2000}, increasing stellar lifetimes. However, this effect only applies to the most massive and rapidly rotating stars of the SMC \citep[][Figure 4]{Brott2011}, which are rare and typically not NS progenitors. Instead, core-collapse can be delayed through increased binarity and binary interactions at low metallicity, which we describe in \autoref{intro:birth:SNRs} and look for in our simulations.
As described above, a star-forming, low metallicity environment increases the number of massive stars and compact objects in binaries, their binding energy and their chance of interacting, as well as rapidly spinning Be stars. This theoretically favours the presence of HMXBs and specifically Be X-Ray Binaries (BeXRBs). 
The identified companions of the SMC HMXBs are Be stars (BeXRB systems), except for SMC\,X-1 which has a supergiant companion \citep[online catalogue of][and references therein]{Haberl2016}.
The number of HMXBs detected in the SMC is larger than the LMC (see \autoref{tab:ratios}), for similar distance and X-ray absorption biases, as well as similar recent star formation rates. \cite{Antoniou2016} found that the SMC is 7--17 times more efficient than the LMC at forming HMXBs in their latest star formation episodes, which they attribute to the SMC's lower metallicity. 
We review several papers that attempt to pin down the environmental effects that cause this overdensity in \autoref{previous-pop-simulations}. 
This metallicity dependence is observed in other galaxies in the local Universe. For example, \cite{Lehmer2024} has shown that the number of HMXBs in galaxies (of any morphology) increases with lower metallicity, scaling for star formation rate and age. Overall, HMXBs offer an independent probe of how low metallicity affects observable neutron stars in the SMC today and we include them in our simulations.



\subsection{Supernova remnants}
\label{intro:birth:SNRs}
Recent star formation allows us to observe the products of NS birth in the SMC, such as supernova remnants and young energetic neutron stars (see \autoref{properties:ages}). The SMC SNR population, which is at most a few tens of kyr old, provides an observational record of recent core-collapse events and therefore constrains the current formation rate, progenitor ages, and possible birth environments of young neutron stars.
There are 24 confirmed SNRs in the SMC \citep[][and references therein]{Cotton2024}. Most are likely the products of core-collapse supernovae \citep[][]{Maggi2019, Auchettl2019, Cotton2024}. \cite{Auchettl2019} determines that the SNRs are associated with the 10 and 40\,Myr star formation peaks of the SMC (see \autoref{intro:sf}). However, the sample of LMC SNRs that have been associated with a star formation peak is very limited \citep{Badenes2009,Yuka2026}.

 The SMC SNR population has been shown to be different to the LMC's, which may be attributed to their metallicity difference. The SMC SNRs offer clues to the progenitors of the compact objects we simulate in this work.
 \cite{Auchettl2019} find that out of the 19 SNRs, 13 came from progenitors formed in the most recent SF peak 10\,Myr ago. These are likely to have a progenitor with a ZAMS mass higher than 21.5\msun{}, where the probability of forming a neutron star or a black hole is unclear (\citealt{Schneider2020},\citealt{Sukhbold2016} Figure 13).     
In parallel, \cite{Leahy2022} find that the SMC SNR explosion energies are 3--4 times larger than the LMC's on average, which they attribute to the lower metallicity of the SMC causing heavier mass at collapse. 
The higher average explosion energies inferred for SMC SNRs may be consistent with differences in progenitor structure at low metallicity, including reduced wind mass loss and more massive pre-supernova cores from a top-heavy IMF (see previous section). More massive progenitors may, in some circumstances, produce more energetic explosions, but there is no simple or monotonic relation between ZAMS mass and supernova explosion energy \citep[see Figure 2 of ][though this is at Solar metallicity]{Muller2016}.  
Low metallicity and faster stellar rotation  in theory do not strongly influence the explosion either, for typical SMC values \citep[][Figure 5]{Luo2025}. 

The SN rate of the SMC (for the last 100\,kyr or so) was most recently updated to 1 per 1200\,yr by \cite{Leahy2022} using the SNR population. \cite{Ridley2010} and \cite{Titus2020} had proposed that one currently emitting pulsar\footnote{No matter the beam direction or whether it has escaped the galaxy.} would be formed every 4--6 centuries in the SMC (see \autoref{previous-pop-simulations}). This rate is 2--3 times higher than the current SNR-based figure.   For the LMC, it is 1 per 200\,yr  \citep{Bozzetto2017}.  The SNR-based rates are uncertain due to SNR faintness (more are still being discovered, e.g. \citealt{Cotton2024}); their formation, visibility and lifetime which depend on their environment; and the incompleteness of surveys and classifications \citep{Sarbadhicary2016}.

The mapping between star formation and present-day SN rates, which are already both observationally uncertain, is further broadened by low metallicity stellar evolution effects detailed in the previous section. Firstly, one could expect that the more massive stars (due to a possible top-heavy IMF) in the SMC would have generally shorter lifetimes and increase the SN rate compared to a higher metallicity galaxy. On the other hand, one reason that could instead decrease the SMC's SN rate is that binarity, and possibly binary interactions, are higher than in the LMC. This can delay stellar evolution\footnote{\cite{Zapartas2017} propose that mergers are the main evolutionary mechanism for delayed core-collapse in 4--8\msun{} stars. See their Figure A.1. at Solar metallicity and their Table 2 for the most important binary effects.}, implying that some young neutron stars may be associated with star formation tens to hundreds of Myr older than expected from single-star evolution. SNRs in regions of the SMC with local SF 50--200\,Myr ago \citep[see figure 3 of][and section 5.2]{Zapartas2017} have been labelled as such delayed SNe \citep{Auchettl2019}. Finally, since the  zero-age main sequence (ZAMS) mass threshold is lower to form a NS at low metallicity due to reduced mass loss \citep{Ibeling2013}, this will also increase the NS progenitors' lifetimes. We look for all these effects in our simulations.
        
        
        
        
Based on the single massive star theoretical predictions from Figure 5 of \citealt{Heger2003} (no white dwarf remnants), if the BH formation fraction is 25\,per cent  (Salpeter IMF at low metallicity), then this results in a NS formation rate of 1 per 1600\,yr based on the \cite{Leahy2022} SMC SN rate. On the other hand, if it is higher at 40\,per cent (\citealt{Heger2003}'s top-heavy IMF at low metallicity), then the NS formation rate is about 1 NS per 3000\,yr.
Overall, the SMC SNR population confirms ongoing core-collapse activity associated with recent and intermediate-age star formation, but binary evolution, uncertain progenitor masses, metallicity influence and SNR selection effects make it difficult to convert the observed remnant census into a precise present-day neutron-star birth rate without binary population synthesis.



\subsection{Magnetars}
\label{intro:birth:magnetars}
In \autoref{motivation}, we noted that extreme transients linked to magnetars have been preferentially observed in SMC-like galaxies. There are known magnetars (candidate and bona fide) in the SMC (\autoref{properties:Bfields}), however we cannot yet simulate them with \compas{}. Recently, it has been proposed that magnetars may be the early (less than 2\,kyr) product of as many as half of core-collapse supernovae \citep{PardoAraujo2026}, which would make them more common in galaxies which, unlike the MW, have experienced strong star formation a few tens of Myr ago (see \autoref{intro:sf}).
However, it is still possible that our simulations will need an excess of very magnetised NSs or magnetar progenitors stars to reproduce the observed SMC NSs. To know what kind of star to look for in our simulations, we summarise what characteristics magnetar progenitors may have in the next paragraphs.

The formation channel of magnetars is still unclear, and there are two main candidates. 
First, the `dynamo' hypothesis involves the strong spin-down of magnetar (born with a rotation period of the order of milliseconds) producing an energetic supernova (SLSN: \citealt{Zhang2025}, or a Type Ic-BL SN: \citealt{RomanAguilar2025}), which are preferentially observed in galaxies similar to the SMC (see \autoref{motivation}). These two SN types could be favoured by processes enhanced at low metallicity: very massive, rapidly spinning stars, and in the case of Type Ic-BL, binary star interactions (see \autoref{intro:metallicity}). 
Second, the `fossil field' hypothesis suggests that strongly magnetised stars result in magnetars. B and O stars are suggested as the progenitors of currently known MW and LMC magnetars in SNRs, with normal supernova energies unlike those of SLSNe and Type Ic-BL CCSNe, thus preferring a fossil field origin \citep[][section 4]{Zhou2019}. On the other hand, \citealt{Makarenko2021} is a population synthesis study challenging a simple fossil-field origin based solely on the measured magnetic fields of massive stars. It is possible that merged stars result in this strong fossil field \citep{Schneider2019,Frost2024,Shenar2023}. 

The classification of the new  MCSNR\,J0100$-$7211  around \smcmagnetar{} \citep{Cotton2024} has not yet been determined, thus we believe further X-ray observations of this host would be particularly interesting. This would extend the sample of the three magnetar SNRs (including the LMC magnetar) studied in \cite{Zhou2019}, who showed that their normal explosion energy and progenitor masses favour a strong fossil field origin.   MCSNR\,J0100$-$7211  is in between two nearby SNRs: IKT\,18 (J0059$-$7210) and IKT\,21 (J0103$-$7209), which are both located in an area which underwent strong SF about 5\,Myr ago, and a smaller SF event 40\,Myr ago, in which only about 10\,per cent of progenitors should have masses between 8--12.5\msun{} \citep{Auchettl2019}, and 90\,per cent with masses over 21\msun{}. This does favour a large progenitor mass and thus the `dynamo' formation hypothesis, but the explosion energy remains to be determined.

Overall, the observational evidence for a direct metallicity dependence of magnetar formation remains limited, and there are not enough known magnetars in the MCs to establish a link currently. For the scope of this paper and the currently available \compas{} methods, our simulations will only be able to draw parallels through populations of young, magnetised neutron stars or massive, rapidly spinning progenitors.

\subsection{Kick velocities}
\label{intro:birth:kicks}

Electron capture core-collapse supernovae  \citep[ECSNe, observed once by][]{Hiramatsu2021} 
are predicted to occur primarily in binary systems \citep{Podsiadlowski2004}, and the increased binarity of the low-metallicity SMC could favour their occurrence \citep[][and see \autoref{intro:metallicity}]{Linden2009}.
ECSNe should produce low supernova kicks \citep[e.g.][]{Gessner2018}. 
Low natal kicks consistent with ECSNe have been observed in binary systems as they are low enough to keep the system bound (e.g. BeXRBs: Figure S18 of \citealt{Valli2025}, DNSs: \citealt{Beniamini2016}).

It has been shown that the SMC's HMXBs, which are still bound systems, also have lower  transverse velocities than in the Milky Way and the LMC (where they are 4 times faster), which was also attributed to an increased number of low kick ECSNe at low metallicity and the prevalence of BeXRBs over supergiant XRBs \citep{Antoniou2010,Antoniou2016,Bodaghee2021}. 
 There are more alternative explanations for the SMC's lower HMXB velocities. First, the increased stellar and remnant masses at low metallicity (as well as potential binary tightening through interactions) could result in greater binding energy \citep{Renzo2019}, and thus the kick impulse could result in a lower velocity. Second,  the candidate HMXB (\autoref{tab:ratios}) companions could be black holes that produced no kick \citep{Shenar2023,Xu2025, Willcox2025}. Finally, the escape velocities of the three galaxies could also play a part in biasing surveys. In any case, these low kicks are applied in the literature to simulate the SMC HMXB population and may have contributed to the HMXB excess in the SMC (see \autoref{previous-pop-simulations}). 

In \autoref{properties:kicks}, we reviewed the measured kicks of NSs in the SMC, which seem to span both extremes. This could reflect the SMC's observed high CCSN energies which may result in high kicks (\autoref{intro:birth:SNRs}) on one end, and low ECSN kicks on the other.  To simulate this, we employ physically motivated kick models in our simulations. We are however unable to yet link the kick to the resulting neutron star period (e.g. lower kick velocities have  been proposed to result in faster NS spins, \citealt{Spruit1998}).



\subsection{Open questions}
\label{questions}
Based on the above literature review, we pose the following questions:

    \begin{enumerate}[leftmargin=*, start=1, label=(\roman*)]
            \item What is the NS formation rate of the SMC? Does it match the previous predictions and the SN rate based on SNRs? Are a top-heavy IMF or low metallicity required to reproduce it? (\ref{intro:sf},\ref{intro:metallicity},\ref{intro:birth:SNRs})
            \item What is the expected ratio of NS to BHs in the SMC? (\ref{intro:metallicity},\ref{intro:birth:SNRs})
            \item Which SF event were the SMC radio pulsars formed in, including the newly discovered ones?  (\ref{intro:sf},\ref{intro:birth:SNRs})
            \item Are the radio pulsars in the SMC younger than in the MW, and is that due to star formation? (\ref{properties:ages}, \ref{intro:sf})
            \item Are pulsars in the SMC more rapidly spinning than in the MW like the stars are? (\ref{intro:metallicity},\ref{intro:birth:magnetars})
            \item Does it match expectations that we only know one pulsar in a binary that is not accretion-powered in the SMC?  (\ref{intro:metallicity})
            \item Is any of the pulsar population originating from delayed SNe? (\ref{intro:metallicity}, \ref{intro:birth:SNRs})
            \item Can the known birth kicks imparted on the SMC pulsars be related to its metallicity? (\ref{properties:kicks},\ref{intro:birth:kicks})
            \item Are NSs in the SMC more magnetised than in the Milky Way? (\ref{properties:Bfields},\ref{intro:birth:magnetars})
    \end{enumerate}
We present our answers in \autoref{conclusion}.

\section{Radio pulsar surveys comparison}
\label{surveys}
In this section, we review the sensitivity of the radio pulsar surveys of the SMC, which is necessary to constrain the detectability of our simulated pulsars in \autoref{COMPAS}. We consider three surveys: \cite{Manchester2006}, \cite{Titus2019} and \cite{Carli2024a}, hereafter M06, T19 and C24 respectively. We assume that all three surveys' de-dispersion trials searched beyond the maximum SMC pulsar dispersion measure (DM, see \autoref{tab:survey-parameters}).
We omit the \cite{McConnell1991} and \cite{Crawford2001} surveys as their two SMC pulsar discoveries were redetected in the M06 survey. Defining survey areas as within the beam contours located at 50\,per cent of maximum sensitivity,
M06 had fuller coverage (about 41 square degrees, for 949 Murriyang beams with a 7\,arcmin radius) than any SMC radio pulsar survey (\autoref{fig:spatial-distribution}).
As detailed in \autoref{properties:spatial}, the M06 footprint extends well outside the SMC and the space occupied by the known SMC NSs, which we approximate as a 10 square degree area disk. Contrastingly, the T19 survey covers about 2.7 square degrees\footnote{The total coverage of T19 is 3.3 square degrees if taking into account all 78 Murriyang beams with a 7\,arcmin radius, but we estimate the area loss due to beams overlapping each other on separate epochs to about 0.6 square degrees.}
and the C24 survey 1.6\,square degrees\footnote{We added the areas of all the MeerKAT beam ellipses for each pointing from the C24 beam maps, choosing the pointing with the largest coverage for repeated passes. If one assumes that the beam tilings are devoid of uncovered space, the total area increases to 1.9\,square degrees.}, with both footprints following along the bar and Wing of the galaxy, where the HMXBs are distributed. 
 Both T19 and C24 surveys were semi-targeted so that a fraction of their coverage included supernova remnants, but overall these are also distributed over the bar and Wing. This is reflected in the fact that only one pulsar (\thirtyseven{}) was discovered through the targeting of its host supernova remnant for both surveys. Because of this and the complex spatial distribution of the SMC (\autoref{properties:spatial}), we simplify the surveys footprints by assuming that they can be considered as a random fraction of the total area (see \autoref{COMPAS:post-processing-params}).

We calculate radio flux density sensitivity limits  using the radiometer equation (\autoref{eq:radiometer}) applied to pulsar observations \citep[p. 265]{handbook}:
\begin{equation}
S_{\text{min}}  = \frac{S/N_{\text{min}}  \times  ( T_{\text{sys}}  + T_{\text{sky}})  \times  \beta }{\epsilon \times G \times  \sqrt{n_{\text{pol}}  \times  t_{\text{obs}}  \times  \Delta\nu }}  \times  \sqrt{\frac{\delta_{\text{obs}}}{1 - \delta_{\text{obs}}}}
\label{eq:radiometer}
\end{equation} 
The parameters of the three surveys are given in  \autoref{tab:survey-parameters}.  Temperature contributions from the ground and the atmosphere, scattering due to birth environment, scintillation effects (see \autoref{properties}), effective bandwidth (due to RFI masking and band characteristics)  and smearing due to de-dispersion step size or folding resolution are not taken into account. We detail our consideration for the pulsar and observation-dependent effective duty cycle, $\delta_{\text{obs}}$, in \autoref{COMPAS:post-processing-params}.


\begin{table*}
\caption{The parameters we use in the radiometer equation (\autoref{eq:radiometer}) for the three surveys studied in this work. In all cases, two polarisations are recorded ($n_{\text{pol}}=2$). We derived the sky temperature in the direction of the centre of the SMC at each survey's central frequency from the \protect\cite{skytemperature} model using \pygsm{} \protect\citep{pygsm}. The harmonics are used to calculate the FFT efficiency factor $\epsilon$, detailed in \autoref{surveys}.}
\label{tab:survey-parameters}
\resizebox{\linewidth}{!}{
    \
\begin{tabular}{ccccc}
\hline
           & \begin{tabular}[c]{@{}c@{}}\textbf{MeerKAT} \\ \textbf{UHF survey} \\ (assumed parameters)\end{tabular}                                               & \textbf{\cite{Carli2024a}}                                                                                                  & \textbf{\cite{Titus2019}}                                                  & \textbf{\cite{Manchester2006}}                                                                       \\ \hline
\begin{tabular}[c]{@{}c@{}}\textbf{Area covered}\\ (out of $\simeq$ 10 square \\ degree SMC)\end{tabular}                          & Whole SMC                                                                                                                             & 1.6 square degrees     & 2.7 square degrees                                                                                                                                           & Whole SMC                                                                                            \\ \hline
\begin{tabular}[c]{@{}c@{}}\textbf{Minimum S/N} \\ $\text{S/N}_{\text{min}}$\end{tabular}                                          & 9 (spectral)                                                                                                                               & 9 (spectral)                                                                                                                & 8 (folded, assumed) & \begin{tabular}[c]{@{}c@{}}7 (spectral, assumed identical \\ to \citealt{Crawford2001})\end{tabular} \\ \hline
\begin{tabular}[c]{@{}c@{}}\textbf{Maximum DM}\\ \textbf{searched} (\dmunits{})\\ (not used in calculations)\end{tabular}          & 350                                                                                                                                        & 350                                                                                                                         & 660                                                                        & 2200                                                                                                 \\ \hline
\begin{tabular}[c]{@{}c@{}}\textbf{Number of FFT} \\ \textbf{harmonics summed}\end{tabular}                                            & 16                                                                                                                                        & 8                                                                                                                           & \begin{tabular}[c]{@{}c@{}}N/A (FFA)\\8 (FFT)\end{tabular}               & \begin{tabular}[c]{@{}c@{}}16 (assumed identical to \\ \citealt{Crawford2001})\end{tabular}          \\ \hline
      \begin{tabular}[c]{@{}c@{}}\textbf{Gain}\\ $G$ (K\,Jy$^{-1}$)  \end{tabular}                                  & \begin{tabular}[c]{@{}c@{}}2.8$\times\frac{44}{64}=$\\ 1.925\end{tabular}                                                                  & \begin{tabular}[c]{@{}c@{}}1.925\\ \citep{Bailes2020}\end{tabular}                                                          & \begin{tabular}[c]{@{}c@{}}0.735 \\ \citep{Manchester2001}\end{tabular}    & 0.735                                                                                                \\ \hline
\begin{tabular}[c]{@{}c@{}}\textbf{Gain after CB} \\ \textbf{and IB corrections}\\ (see \autoref{surveys})\end{tabular}            & {\begin{tabular}[c]{@{}c@{}}Dependent on beam position\\ IB loss: 0--11\,per cent\\ Average CB loss: 29\,per cent\end{tabular}} & \begin{tabular}[c]{@{}c@{}}Dependent on beam position\\ IB loss: 0--13\,per cent\\ Average CB loss: 32\,per cent\end{tabular} & 0.45                                                                       & 0.45                                                                                                 \\ \hline
\begin{tabular}[c]{@{}c@{}}\textbf{System temperature} \\ $T_{\text{rec}}$ (K)\end{tabular}                                        & 20                                                                                                                                         & \begin{tabular}[c]{@{}c@{}}18\\ \citep{Bailes2020}\end{tabular}                                                             & \begin{tabular}[c]{@{}c@{}}23 \\ \citep{Keith2010}\end{tabular}            & \begin{tabular}[c]{@{}c@{}}21\\ \citep{Manchester2001}\end{tabular}                                  \\ \hline
\begin{tabular}[c]{@{}c@{}}\textbf{Centre frequency} \\ $\nu$ (MHz)\end{tabular}                                                   & 816                                                                                                                                        & 1284                                                                                                                        & 1382                                                                       & 1374                                                                                                 \\ \hline
\begin{tabular}[c]{@{}c@{}}\textbf{Number of }\\ \textbf{frequency channels}\end{tabular}                                          & 4096                                                                                                                                       & 2048                                                                                                                        & 1024                                                                       & 96                                                                                                   \\ \hline
\begin{tabular}[c]{@{}c@{}}\textbf{Bandwidth}\\  (MHz)\end{tabular}                                                                & 544                                                                                                                                        & 856                                                                                                                         & 400                                                                        & 288                                                                                                  \\ \hline
\begin{tabular}[c]{@{}c@{}}\textbf{Sampling time} \\ ($\upmu$s)\end{tabular}                                                       & 240                                                                                                                                        & 153                                                                                                                         & 64                                                                         & 1000                                                                                                 \\ \hline
\begin{tabular}[c]{@{}c@{}}\textbf{Digitisation correction} \\ \textbf{factor} $\beta$\\  \citep{digitisationfactors}\end{tabular} & \begin{tabular}[c]{@{}c@{}}1.0\\ (8 bit)\end{tabular}                                                                                      & \begin{tabular}[c]{@{}c@{}}1.0\\ (8 bit)\end{tabular}                                                                       & \begin{tabular}[c]{@{}c@{}}1.06\\ (2 bit)\end{tabular}                     & \begin{tabular}[c]{@{}c@{}}1.25\\ (1 bit)\end{tabular}                                               \\ \hline
\textbf{Integration time} (s)                                                                                                      & 3600                                                                                                                                       & 7200                                                                                                                        & 15000                                                                      & 8400                                                                                                 \\ \hline
\begin{tabular}[c]{@{}c@{}}\textbf{Sky temperature} \\ $T_{\text{sky}}$ (K)\end{tabular}                                           & 11.9                                                                                                                                       & 7.0                                                                                                                         & 6.6                                                                        & 6.6                                                                                                  \\ \hline
\end{tabular}
    } 
\end{table*}

Away from the pointing boresight, the sensitivity of coherent beams (CBs) is reduced by the response of the incoherent beam (IB). We use the library \textsc{katbeam}\footnote{\href{https://github.com/ska-sa/katbeam}{https://github.com/ska-sa/katbeam}} to calculate the MeerKAT UHF and L-band primary beam sensitivities. We find that the MeerKAT IB response at the L-band centre frequency 
is approximately Gaussian within the typical\footnote{Most pointings' surveyed area were dominated by the central CB tiling for C24, but stronger losses apply to occasional tilings further from boresight (see the appendix of C24), which are ignored here.} 15\arcmin{} radius central CB tilings of C24. This results in a flat distribution of sensitivity losses between about 0 and 13\,per cent. We estimate the tiling radius of an ongoing MeerKAT UHF survey of the SMC to be about 22\arcmin{}, for which we obtain a flat distribution of sensitivity losses spanning 0 to 11\,per cent in the UHF IB model. For Murriyang, we assume a fixed average 12.5\,per cent loss from the boresight value. This has been calculated as a weighted mean using Table 1  of \cite{Manchester2001}, taking into account the number of beams in each ring of the Parkes Multi-Beam receiver (PMB). 

The gain can be further reduced by the location of a pulsar in a CB. For Murriyang's PMB tilings, which overlap at the 50\,per cent sensitivity contour of each beam, we assume a fixed average 30\,per cent sensitivity loss \citep[][section 2.3]{Manchester2001}. For the MeerKAT CBs, we analyse 8 two-dimensional CB models generated with \mosaic{} (at the central frequency of L-band) in C24 for 8 central CB tilings, where the beams were overlapping at their 50\,per cent sensitivity contours. We find that the beam response is complex and dependent on the MeerKAT antennas used at the time of the observation, but generally has a non-Gaussian shape. Typically, a small central area of the beam has sensitivity greater than 80\,per cent, while the outer beam response, which dominates the beam area, is closer to 50--60\,per cent. This results in an average sensitivity over the CB tiling of about 68\,per cent (similar to that found in \citealt{Turner2024}). We average the sensitivity loss distributions of the 8 coherent beams and fit a half Gaussian distribution.  The resulting single CB distribution has a peak at its maximal loss, 50\,per cent,  a tail extending towards 0\,per cent loss, and a standard deviation of 24\,per cent. Similarly, we use one simulated beam response for the current MeerKAT UHF survey and find a half-Gaussian distribution with a standard deviation of 35\,per cent.

\begin{figure}
\centering
\includegraphics[width=\linewidth]{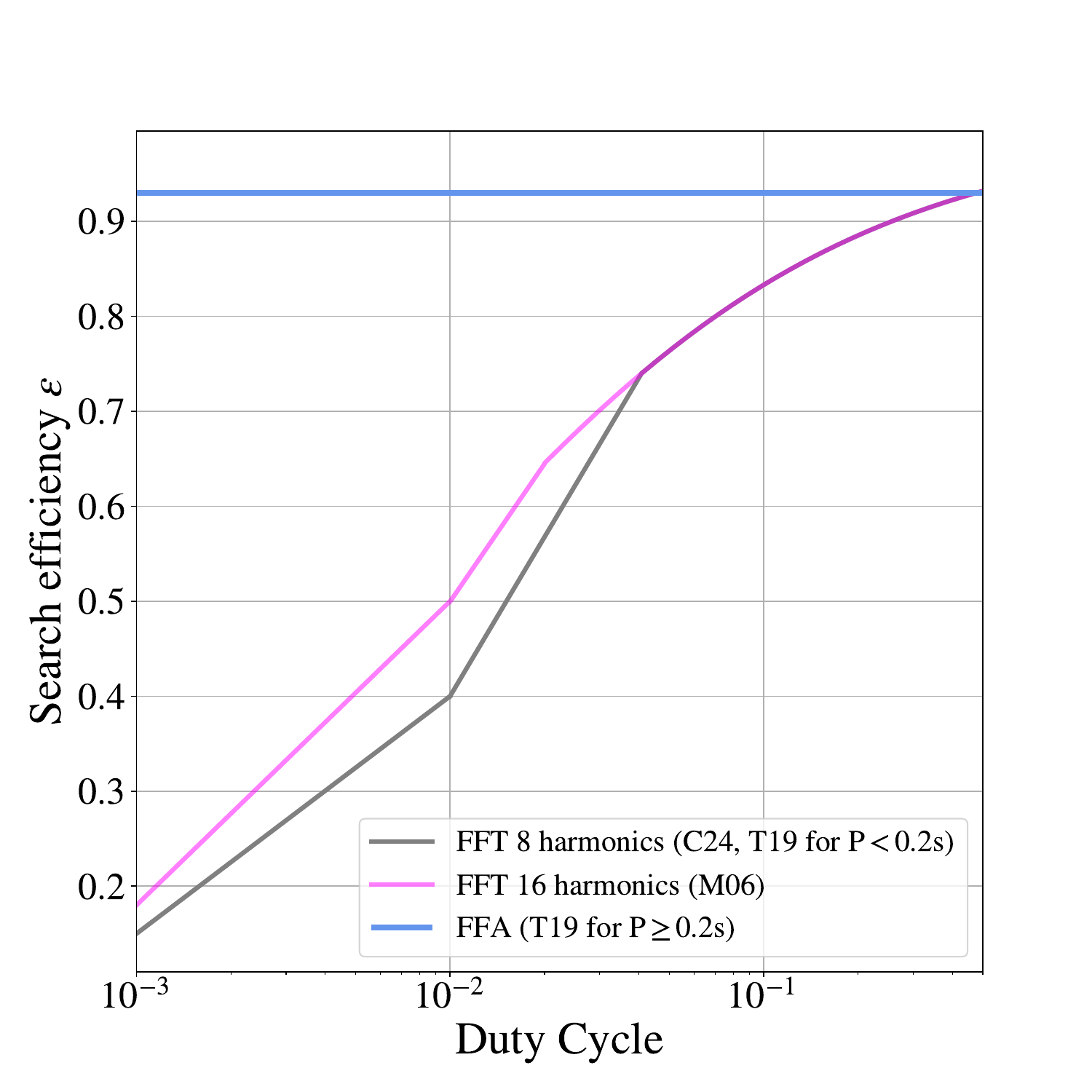}
\caption{The value of search efficiency $\epsilon$ in \autoref{eq:radiometer}, approximated from Figure 3 (right panel) of \protect\cite{riptide}.}
\label{fig:search-efficiencies}
\end{figure}

It is well known that long-period pulsars are difficult to detect with FFTs due to their small duty cycles (see \citealt{riptide}). As in the MW, this may bias the known population of pulsars to periods less than a few seconds, which may be mimicked in simulations with other pulsar evolution parameters.    T19 conducted two searches of their observations, one based on a Fast Fourier Transform (FFT, like C24 and M06) for periods below 200\,ms,  and one using a Fast Folding Algorithm (FFA) for longer periods. T19's FFA search is most sensitive at all duty cycles \citep[where the efficiency $\epsilon_{\text{FFA}}=0.93$]{Morello2019}.
To account for the sensitivity loss of FFT searches for pulsars with small duty cycles (i.e. with more harmonics), we use the following set of equations, illustrated in \autoref{fig:search-efficiencies}.
For 8 harmonics summed (C24, T19 for periods below 200\,ms), we approximate the efficiency, from Figure 3 of \cite{riptide}, as:
\begin{equation}
    \epsilon_{\mathrm{FFT}}(\delta_{\text{obs}}) =
    \begin{dcases}
        \left(1 + 4.73 \times 10^{-2}\times \delta_{\text{obs}}^{-0.627}\right)^{-1}
            & \delta_{\text{obs}} > 4.1\% \\[8pt]
        0.5565 \times \log_{10}(\delta_{\text{obs}}) + 1.513
            & 1\% < \delta_{\text{obs}} \leq 4.1\% \\[8pt]
        0.25 \times \log_{10}(\delta_{\text{obs}}) + 0.9
            & \delta_{\text{obs}} < 1\%.
    \end{dcases}
\end{equation}
Using that same Figure we approximate the efficiency for 16 harmonics summed to be:
\begin{equation}
    \epsilon_{\mathrm{FFT}}(\delta_{\text{obs}}) =
    \begin{dcases}
        \left(1 + 4.73 \times 10^{-2}\times \delta_{\text{obs}}^{-0.627}\right)^{-1}
            & \delta_{\text{obs}} > 2\% \\[8pt]
        0.4817 \times \log_{10}(\delta_{\text{obs}}) + 1.463
            & 1\% < \delta_{\text{obs}} \leq 2\% \\[8pt]
        0.32 \times \log_{10}(\delta_{\text{obs}}) + 1.14
            & \delta_{\text{obs}} < 1\%.
    \end{dcases}
\end{equation}
For 32 harmonics summed, we use equation 4 of \cite{riptide}:
$(1 + 4.73 \times 10^{-2} \times \delta_{\text{obs}}^{-0.627})^{-1}$, for all duty cycles.
    

We compare the flux density sensitivities of all three surveys as a function of pulsar period in \autoref{fig:survey-sensitivities}.  We also overlay the discovery flux densities of the the SMC pulsars. In the figure, everything is scaled to 1400\,MHz assuming a $-$1.6 pulsar spectral index \citep{Jankowski2018}. This can  introduce an error compared to the pulsar's real discovery flux if their spectral index is quite different from $-1.6$, but all discoveries were made at L-band near 1400\,MHz, reducing this risk. Observed SMC pulsar flux densities can be highly variable (see \autoref{properties}), therefore the values plotted are only valid for the discovery observation. The pulsars can be discovered away from the IB/CB centre, which results in a decreased gain. To reflect discovery values, this is not taken into account\footnote{We do take into account that one pulsar was discovered with 40 instead of 44 MeerKAT antennas in C24.}, and results in an artificially decreased pulsar flux density. For simplicity, for the sensitivity curves in \autoref{fig:survey-sensitivities} only, we use the median DM of the SMC, 115\dmunits{} and an intrinsic pulsar duty cycle of 2.5\,per cent, which is why some of the pulsars with a smaller duty cycle are below their discovering survey curve (see next section for a discussion of duty cycles).
For C24 and T19, we can calculate the discovery pulsar flux densities with \autoref{eq:radiometer}, using the discovery folded S/N (where $\epsilon$ is not needed) and duty cycle (the latter is calculated using the pulsar period and its effective pulse width at discovery, thus not needing any pulse smearing terms, described in \autoref{COMPAS:post-processing-params}). 
For the \cite{McConnell1991,Crawford2001} and \cite{Manchester2006} surveys, the pulse width and S/N in the discovery observations are not provided, so we use their flux density value as an approximation. The values these authors used in \autoref{eq:radiometer} to calculate the pulsar flux densities are unknown and different from \autoref{tab:survey-parameters}, and thus are not directly comparable with the sensitivity curves.

There have been two searches for pulsars in significantly accelerated systems in the SMC: \citealt{Ridley2013} (a reprocessing of the M06 survey) and C24. 
Binary pulsars in the SMC can still be found with a single-epoch periodicity search if the signal smearing due to  acceleration is small enough, which is expected to be common as we can reasonably expect that there will be pulsars in binary systems with wide orbits, light companions, and/or have periods longer than a few tens of milliseconds.  Indeed, the binary nature of the only confirmed extragalactic pulsar \fortyfive{} was brought to light in \cite{Kaspi1994} from timing observations, years after the discovery by \cite{McConnell1991}.
 Both \cite{Ridley2013} and C24 searched up to accelerations of $\pm50$\,m\,s$^{-1}$, allowing for short orbital period binaries with compact companions \citep[see Figure 6.4 of][]{mythesis}.  However, the C24 acceleration search was performed on observations that were segmented in time, and therefore of reduced sensitivity by a factor of $\sqrt{6}$ compared to their maximum sensitivity.


\section{Previous NS population estimates}
\label{previous-pop-simulations}

From the first discovery, authors have attempted to estimate the total number of SMC radio pulsars based on the known Galactic pulsar radio luminosity and spatial distribution. Indeed, \cite{McConnell1991} relied on their estimate that 1 in 5000 pulsars in the MW was brighter than their 400\,MHz luminosity limit, meaning that about 5000 SMC pulsars could be beaming towards us. If we estimate that about 1 in 5 pulsar beams intersect the Earth's position \citep{Tauris1998}, their total population estimate of emitting radio pulsars was about 25$\times10^3$.  They found a different number using a second approach: scaling the local MW radio pulsar density to the SMC mass. However, the approach was likely invalid due to the lack of star formation scaling.
\cite{Crawford2001} discovered another SMC pulsar and refined this second method by considering an increased star formation rate (compared to the MW) to scale the (then also updated) local MW pulsar density. 
This returned a population of about 1000 pulsars beaming in our direction. However, they also separately estimated that 1 in 2000 MW pulsars were brighter than this new survey's luminosity limit, meaning that there should be about 4000 pulsars beaming in our direction, using the two discoveries at the time. The two methods were again in tension with each other, but all scalings used had large uncertainties (such as the MW luminosity law, or the mass and SF rate of the SMC). Their final method was to use an estimate of the SMC's supernova rate of 0.2--0.7 per millennium (now updated to 0.8, \citealt{Leahy2022}), which they found to result in about 500--2500 pulsars beaming towards us. However, they assumed that every supernova formed a NS\footnote{With a 10\,Myr radio lifetime, and 1 in 3 beaming in our direction.}, which we now know is probably untrue in the SMC (see \autoref{intro:birth:SNRs}  for discussions of massive progenitors). Their estimates of pulsars beaming towards us therefore ranged from 500 (SNe) to 4000 (radio luminosity scaling), which translates to 2.5--20$\times10^3$  emitting  pulsars. 
\citealt{Ridley2010} (hereafter R10) took a more detailed radio luminosity approach and simulated enough pulsars with \textsc{PSRPOP} \citep{Lorimer2006} to recreate the 5 SMC radio pulsars known at the time. We show the parameters of their simulations in \autoref{tab:radiopops}, which resulted in an underlying population of between 55--450$\times10^3$ emitting pulsars depending on assumptions.

The rest of the SMC neutron star population simulations in the literature employed rapid stellar population synthesis, which allows more rigorous scalings and a comprehensive study of the NSs and their companions.  We choose five recent studies focused on SMC massive stars and their evolved products: \citealt{Titus2020} (hereafter T20), \citealt{Vinciguerra2020}, \citealt{Liu2023}, \citealt{Schurmann2025},  and \citealt{Oller2026}. 
Each used a distinct rapid binary evolution software suite to achieve different goals. We compare some of their parameters and results with ours in \autoref{COMPAS}. 
Out of the above, T20 is the only paper focused on the pulsar population. The other four papers simulate mostly HMXBs and do not state the total (irrespective of companion type or whether they are bound) number of neutron stars in their simulation or describe their properties. All four papers agree that low birth kicks  and and increased accretion efficiency are necessary to reproduce the observed SMC HMXB population, but they do not agree on  the need for a bursty SFH.
T20 used \textsc{SeBa} \citep{SeBa} to simulate the NS population of the SMC (with or without companions) and then attributed radio pulsar properties to them. We follow a similar process in this work (\autoref{COMPAS}), with an added focus on the properties of the pulsars and their potential companions. 
They counted 60--160 HMXB systems in their simulations, which is consistent with observations. With their preferred models, they reproduced the 5 pulsars detected by  \cite{McConnell1991}, \cite{Crawford2001} and \cite{Manchester2006}. They did not include the \cite{Titus2019} survey due to its incomplete coverage.
They found that most of the pulsars were formed in the 40\,Myr SF peak of the SMC (like \citealt{Auchettl2019}'s NS progenitor SNRs described in \autoref{intro:birth:SNRs}, and the HMXBs presented in \autoref{properties:ages}).

We compare their results to ours and R10's in \autoref{COMPAS:results:comparison}. We note that prior to considering the SMC's escape velocity\footnote{R10 finds that 67.2\,per cent of all pulsars in the SMC should escape the Cloud and thus not be found in surveys, which inflates their total numbers. We find a smaller fraction in \autoref{COMPAS:results}, and T20 does not apply this correction.}, R10 and T20's numbers are nearly in agreement despite their different method and assumptions.
T20 obtained a total of 180$\times10^{3}$ pulsars formed in the last 100\,Myr that are not dead today with their preferred model (irrespective of beaming direction), which gives a (currently emitting) pulsar born every 5--6 centuries, which is still much higher than the literature's supernova rate for the SMC (see \autoref{intro:birth:SNRs}). In comparison, R10 had concluded that there are about 110$\times10^{3}$ emitting pulsars\footnote{We obtained this number by multiplying their number of emitting pulsars emitting in our direction by their beaming factor of 10, to obtain the total number of emitting pulsars.} in the SMC today, and that NSs were born in the SMC every four centuries or so (irrespective of current emitting state).

Finally, T20 stated that 4\,per cent of the pulsars should be in binaries today with their preferred model. However, they also found that most radio pulsars that surveys detect should be in binaries. We know from observations that it is not the case (see \autoref{properties:kicks}). We compare their binary sample to ours in \autoref{COMPAS:results:comparison}.

\section{Population estimation}

\label{COMPAS}  

As seen in the previous section, no NS population simulation of the SMC has included the pulsar discoveries of T19 and C24. \cite{Titus2020} simulated a SMC pulsar population from 5 detected radio pulsars, and there are now 14 published discoveries with a period derivative. Most recent SMC massive star population syntheses focused on NSs in binaries. Furthermore, there has been no study in the literature of the Magellanic Cloud radio pulsar properties beyond their number and luminosity. Therefore, we simulate the massive star population of the SMC with the aim of reproducing the properties of the known SMC NSs (it has been done for the MW: e.g. \citealt{Song2025}, \citealt{PardoAraujo2025}) and their companions. We study  their number, luminosity, spin period and derivative, kicks, binary parameters, as well as their derived age and magnetic field, with a particular focus on the radio pulsars. In \autoref{COMPAS:results}, we compare these simulated characteristics to the known SMC NS population properties reviewed in \autoref{properties}, and the influence of galactic properties detailed in \autoref{SMC-properties-impact-litreview}.

\subsection{COMPAS parameters}
\label{COMPAS:params}

\begin{table*}
\caption{The parameters varied in each \compas{} model. We generate a million binaries in each model with default parameters described in \autoref{COMPAS:params}.  The asterisks denote parameters used in \protect\citealt{Song2025}'s preferred Galactic PN1-B1-D4 model. Each simulation is split into 10 runs that are given the same set of random seeds. \textdagger See \autoref{COMPAS:post-processing-params} for details. }

\label{tab:compas-params}
\resizebox{\linewidth}{!}{
    \
\begin{tabular}{ccccccc}
\hline
\textbf{COMPAS model}                                                                & \textbf{A}                                                                            & \textbf{B} & \textbf{C} & \textbf{D} & \textbf{E} & \textbf{F} \\ \hline
\textbf{COMPAS version}                                                                & 03.22.01                                                                            & 03.22.01 & 03.22.01 & 03.29.04 & 03.29.04 & 03.29.04  \\ \hline
\textbf{IMF}                                                                         & \cite{Kroupa2001}$^{*}$                                                              &     \cite{Kroupa2001}$^{*}$       &    \cite{Kroupa2001}$^{*}$      &    \cite{Kroupa2001}$^{*}$ & \cite{Kroupa2001}$^{*}$  & \begin{tabular}[c]{@{}c@{}} Top-heavy\\(see \autoref{COMPAS:params})\end{tabular}    \\ \hline

\textbf{\begin{tabular}[c]{@{}c@{}}Average ZAMS mass\\per binary (\msun{})\end{tabular}}                                             &  21.68                                                                                   &     21.68       &        21.68  & 20.27 & 20.25 & 27.36 \\ \hline
\textbf{\begin{tabular}[c]{@{}c@{}}Percentage of true$^{\dagger}$\\IMF simulated\end{tabular}}                                             & 26.0                                                                                  &     26.0       &     26.0    &     26.0 & 26.0  & 53.6 \\ \hline
\textbf{\begin{tabular}[c]{@{}c@{}}Birth magnetic\\ field distribution\end{tabular}} & \begin{tabular}[c]{@{}c@{}}Flat between\\ 10$^{11}$--10$^{13}$ G$^{*}$\end{tabular}   &     \begin{tabular}[c]{@{}c@{}}Flat between\\ 10$^{11}$--10$^{13}$ G$^{*}$\end{tabular}       &     \begin{tabular}[c]{@{}c@{}}Flat between\\ 10$^{11.5}$--10$^{12.5}$ G\end{tabular}    &     \begin{tabular}[c]{@{}c@{}}Flat between\\ 10$^{11.7}$--10$^{12.7}$ G\end{tabular}    &     \begin{tabular}[c]{@{}c@{}}Flat between\\ 10$^{11.7}$--10$^{12.7}$ G\end{tabular}  &     \begin{tabular}[c]{@{}c@{}}Flat between\\ 10$^{11.7}$--10$^{12.7}$ G\end{tabular}  \\ \hline
\textbf{\begin{tabular}[c]{@{}c@{}}Magnetic field \\ decay timescale\end{tabular}}   & 1\,Myr$^{*}$                                                                          &      10\,Myr           &     1\,Myr$^{*}$     &      10\,Myr &      10\,Myr &      10\,Myr     \\ \hline
\textbf{\begin{tabular}[c]{@{}c@{}}Kick\\distribution\end{tabular}}                                                           & \cite{MandelMuller2020}$^{*}$                                                         &      \begin{tabular}[c]{@{}c@{}}Maxwellian\\ECSN/USSN: 30\kms{}\\CCSN: 217\kms{}\end{tabular}       &       \cite{MandelMuller2020}$^{*}$  & \begin{tabular}[c]{@{}c@{}}\cite{MandelMuller2020}\\as recalibrated by\\\cite{Disberg2026}\end{tabular}     & \begin{tabular}[c]{@{}c@{}}\cite{MandelMuller2020}\\as recalibrated by\\\cite{Disberg2026}\end{tabular}    & \begin{tabular}[c]{@{}c@{}}\cite{MandelMuller2020}\\as recalibrated by\\\cite{Disberg2026}\end{tabular}   \\ \hline
\textbf{Metallicity}                                                                 & 0.004                                                                                 &       0.004       &      0.004   &      0.004  &  0.0142 & 0.004   \\ \hline
\textbf{\begin{tabular}[c]{@{}c@{}}Accretion\\efficiency\end{tabular}}                                                        & \begin{tabular}[c]{@{}c@{}}Default$^{*}$\\(thermal timescale)\end{tabular} &     0.5 (fixed)      &  0.5 (fixed)    & \cite{Lau2024}  & \cite{Lau2024} & \cite{Lau2024}    \\ \hline

\end{tabular}
}
\end{table*}

We use the rapid binary population synthesis suite \compas{}, with default parameters as described in section 2 of \citealt{Song2025}'s MW pulsar population simulation (and references therein) unless stated. We also list the fixed parameters of our runs in Appendix A and summarise some here. We generate one million binaries for each \compas{} model with primary star masses between 5 and 150\msun{}, following a specified initial mass function. The less massive secondary star is drawn from a flat distribution of 1 to 100\,per cent of the primary mass (with a minimum mass of 1\msun{} for \compas{} model 03.22.01). Orbits are initially circular with a range of separations and periods.
The binaries can evolve for up to 200\,Myr. \cite{Titus2020} had picked 100\,Myr as a reasonable evolution time cut-off for the relevant stars to have time to become NSs. We choose this longer cut-off  to test if any delayed supernovae push this boundary (see \autoref{intro:birth:SNRs}).
We use the \compas{} implementation of pulsar evolution as described in section 2.3 of \cite{Song2025} and references therein. In short, when a star evolves to a neutron star remnant in the simulation, it is attributed a birth magnetic field and period. The NSs then experience, over the rest of the simulation time, magnetic braking spin-down (with a braking index of 3) and magnetic field decay. At this stage, we are unable to simulate magnetars, pulsar recycling, neutron stars from accretion-induced collapse or mergers, and the evolution of the angle between the rotational and magnetic axes, which we fix at 90\textdegree{} (see \autoref{COMPAS:results:ppdot} for a discussion of this and magnetic braking).

In \autoref{tab:compas-params}, we give the \compas{} parameters that were varied in our simulations, applying lessons learned from previous SMC stellar population syntheses (\autoref{previous-pop-simulations}).  At first, we set the birth period\footnote{See \autoref{tab:radiopops}.} and magnetic field distributions from the preferred MW pulsar model PN1-B1-D4 of \cite{Song2025} as well as their short magnetic field decay timescale of 1\,Myr (discussed in their sections 2.4 and 3.6). We also initially used their preferred birth kick distribution \citep{MandelMuller2020}, as described in their section 2.2, then later the recalibrated version from \cite{Disberg2026}. CCSNe kicks that decrease with the amount of binary stripping are encapsulated in this model (as the kicks scale with ejecta mass), which \cite{Schurmann2025} emphasise as an important effect in their section 6.3.
\cite{Vinciguerra2020}, \cite{Liu2023},  and \cite{Schurmann2025} use custom reduced (0--50\kms{}) kicks for ECSNe, which we also try in model B, along with ultra-stripped supernovae (USSN) kicks \citep{Tauris2015,De2018}. \cite{Titus2020} only have CCSNe in their simulations but this effect is conveyed through the use of the \cite{Verbunt2017} observed bimodal kick distribution (see \autoref{intro:birth:kicks}). Finally, like \citealt{Song2025} (section 2.2), we do not allow ECSNe in wide binaries \citep{Willcox2021}. 

We first employ the \compas{} default thermal model of accretion efficiency between interacting stars. Then, we increase the accretion efficiency to a fixed strong value in models B and C \citep{Vinciguerra2020,Schurmann2025} and finally apply the physically motivated `HAMSTARS' prescription in later models \citep{Lau2024}.
We did not vary our orbital period distribution as \cite{Liu2023} and \cite{Oller2026} find their simulations are insensitive to some alternatives, while \cite{Oller2026} and \cite{Schurmann2025} find opposite effects for the same distributions.

Since the IMF could be modified at low metallicity, we tried a top-heavy power-law IMF with an exponent of $-1.90$ in model F, following  \citealt{Schneider2018} and \citealt{Auchettl2019} (see \autoref{intro:metallicity} and \autoref{intro:birth:SNRs}).
The metallicity was increased to the MW value in model E to understand its effect on the simulations. 


\subsection{Processing the COMPAS output}
\label{COMPAS:post-processing-params}
\begin{table*}
\caption{The SFHs used in each \compas{} post-processing scripts, which are also shown in \autoref{fig:sfh}.}
\label{tab:sfhs}
\begin{tabular}{ccccc}
\hline
   & \textbf{1} & \textbf{2}  & \textbf{3} & \textbf{4} \\ \hline
\textbf{SFH}                                                             &       \begin{tabular}[c]{@{}c@{}} Flat \\ Total:\\ 12.5$\times10^{6}$\msun{}\end{tabular}      &     \begin{tabular}[c]{@{}c@{}}\cite{Rubele2015} \\ (no uncertainty) \\ Total:\\ 12.5$\times10^{6}$\msun{}\end{tabular}       &  \begin{tabular}[c]{@{}c@{}}\cite{Harris2004} \\ (no uncertainty) \\ Total:\\ 29.7$\times10^{6}$\msun{}\end{tabular} &  \begin{tabular}[c]{@{}c@{}}\cite{Rubele2015} \\ (maximum) \\ Total:\\ 14.7$\times10^{6}$\msun{}\end{tabular} \\ \hline

\end{tabular}
\end{table*}

\begin{figure}
\centering
\includegraphics[width=\linewidth]{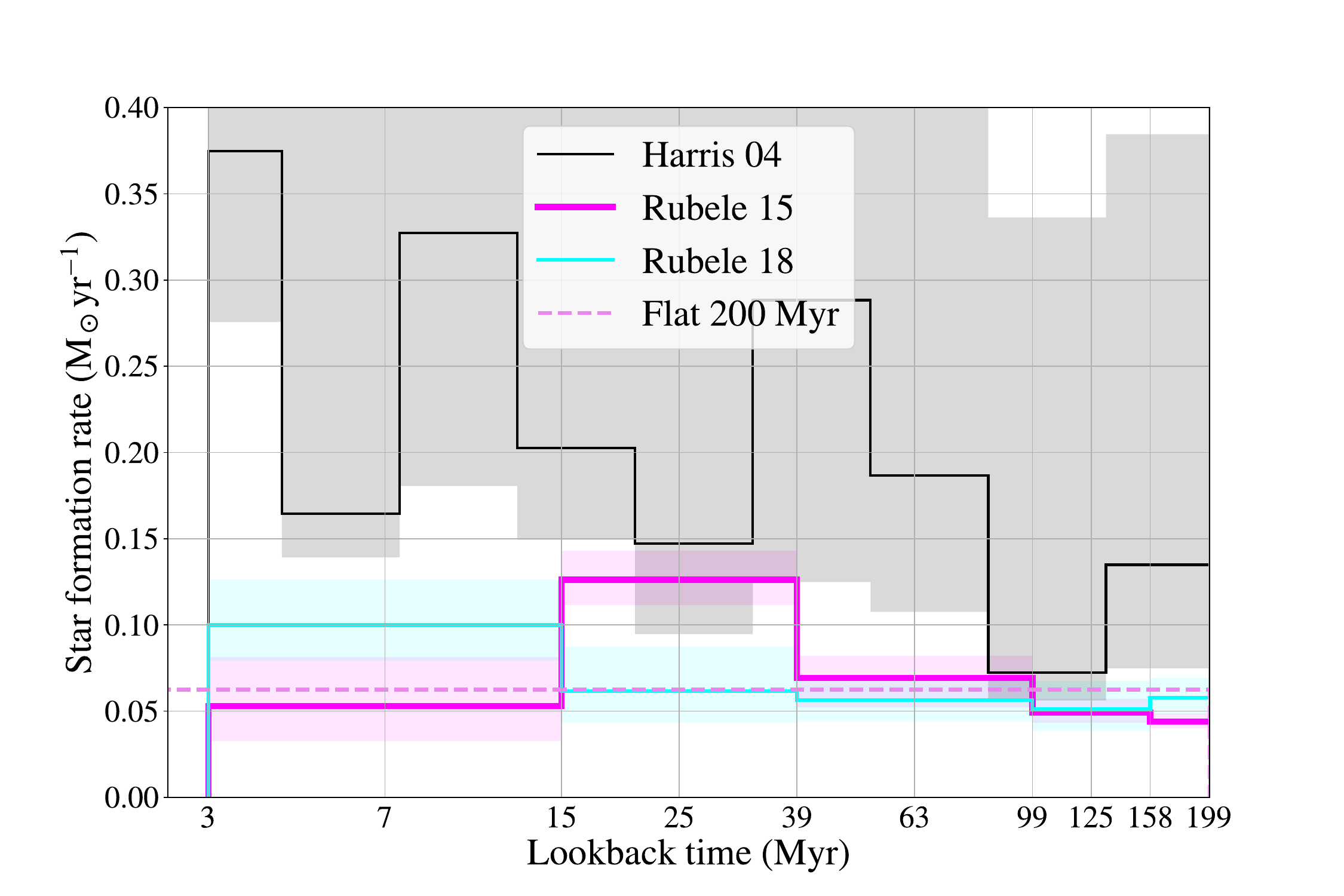}
\caption{The star formation histories considered in this work. The shaded regions are the errors on star formation rates in individual lookback time bins, which are partly out of the figure for \protect\cite{Harris2004}. More information is given in \autoref{tab:sfhs}.}
\label{fig:sfh}

\end{figure}
We begin the processing of the \compas{} outputs with the scripts from \cite{Song2025} described in their sections 2.5 (birth and death), 2.7.1 (radio luminosity), 2.7.3 (beaming), and 2.9 (reusing \compas{} output). We summarise the scripts below but note that we do not simulate galactic dynamics and gamma-ray pulsars, or use \textsc{psrevolve}.  
To increase the number of simulated NSs that are potentially detectable at the present day, we make 15 copies of each \compas{} binary system that resulted in at least one NS at any point in their 14\,Gyr evolution. We do not use the rest of the \compas{} output.
We then assign a birth time to each binary system according to the SFH chosen (described in the next paragraph), up to the cut-off lookback time of 200\,Myr relative to the present day. 
As explained in the previous section, \compas{} provides the timeline of a neutron star's period, period derivative and magnetic field. We observe the systems in their evolutionary state at the present time. We apply a simple `death line' from \cite{Rudak1994}, where a pulsar's emission theoretically ceases, to label pulsars that are presently `dead' based on their period and period derivative today. Then, we attribute a radio luminosity (as observed today) drawn from a log-normal distribution from \cite{Szary2014}, with deliberately no dependence on any other parameter, which we discuss in \autoref{COMPAS:results:comparison}. The random draw is also consistent with the observation that pulsars in the MC have highly variable fluxes (\autoref{properties}). However, extremely `efficient' radio pulsars may result from this draw, i.e. converting more than 1\,per cent of their spin-down energy into radio emission, which we also consider `dead' according to \cite{Szary2014}, and most of them are low spin-down pulsars near the death line. Very few pulsars with an efficiency larger than this exist\footnote{This is not due to survey biases, as such pulsars would be bright.} in the Milky Way, even with more advanced measurement methods \citep[][Figure 11]{Keith2026}. We note that very low efficiency (i.e. very energetic but very faint in the radio) pulsars may exist in the SMC \citep{Carli2022} and are included in this simulation.  Low spin-down energy pulsars near the death line with bright radio luminosities can still exist in our simulations and vice versa. 

We need to consider that we are only simulating the high-mass end of the true stellar population. To correct for this, we employ the method of \cite{Liu2023} and \cite{Oller2026}, which is different to that of \citealt{Song2025} (section 3.1). Using the  \compas{} version 03.29.04, we sample the IMF fully, setting the minimum primary star mass at 0.08\msun{}. Then, we count the mass of all the systems that have a primary star with a mass larger than 5\msun{} in this full IMF sample. We find that these massive binary systems we simulate represent 26\,per cent\footnote{We noticed after the analysis was complete that the average mass of a binary system decreased from 1.3\msun{} to 0.9\msun{} (similar to \citealt{Titus2020}'s) in the Kroupa IMF sampling between \compas{} versions 03.22.01 and 03.29.04. This was due to a \href{https://github.com/TeamCOMPAS/COMPAS/issues/1413}{change} in the sampling at low masses, and the secondary mass floor not being enforced in the latter version.  This only affected the mass of our simulated binaries slightly (see \autoref{tab:compas-params}), and we verified that this only changed the 26\,per cent scaling above by  1\,per cent, and by 3\,per cent for the earlier model. The mass ratio is flat  with the new version but this will be \href{https://github.com/TeamCOMPAS/COMPAS/issues/1505}{reversed}.}
of the full \citealt{Kroupa2001} IMF. Therefore, for each unit Solar mass in our simulations, we have a $\frac{1}{0.26}\times15\simeq58$ times larger underlying stellar population (counting the 15 times we reuse the output). This is why we do not simulate low-mass systems: it would be too computationally expensive.
We also calculate the aforementioned percentage for our top-heavy IMF (see \autoref{COMPAS:params}) except that we compare our model F simulation to a  Kroupa IMF up to 0.5\msun{} and the flatter model F IMF at higher masses. The latter is scaled to match the density of the Kroupa IMF within $\pm0.05$\msun{} around the join.
We have also tried adding single stars to  model D, where we used a \compas{}  full Kroupa IMF  draw in Single-Star Evolution (SSE) mode to again calculate this percentage.


We show the SFHs we have tested in \autoref{tab:sfhs} and \autoref{fig:sfh}.
We can first emulate a constant star formation history by attributing a flat distribution of binary birth times over the last 200\,Myr (SFH 1). We have also tried applying the \cite{Rubele2015} and \cite{Harris2004} SFHs (without uncertainties) where the latter has the most mass and is also more bursty.  SFH 2 and 4 \citep{Rubele2015} benefit from a decade of improved observational and modelling techniques, as well as better sensitivity than SFH3 \citep{Harris2004}, but less time resolution over the last 200\,Myr.

The total\footnote{Including all simulated systems, not just the ones that produce a NS.}, IMF and reuse-corrected simulated mass is, by design, larger than the real amount of stellar mass formed in the SMC over the 200\,Myr lookback time, by a mass scaling factor (\autoref{tab:compas-postproc-results}, \autoref{tab:compas-postproc-results-with-dead-NSs}). We use this factor to draw random samples of present-day NSs from our simulations, which are then assumed to represent realisations of the SMC population of pulsars. We draw 100 realisations to obtain the errors in \autoref{tab:compas-postproc-results} and \autoref{tab:compas-postproc-results-with-dead-NSs}.

The last step to process the \compas{} output is to constrain the detectability of each generated neutron star. We assume all the emitting  NSs have a radio beam, no matter how faint their luminosity is. We then go through the following checks:

Is the NS:
\begin{enumerate}[label=(\alph*), leftmargin=*, start=1]
\item the result of accretion-induced collapse or a merger?
\item in a binary undergoing Roche Lobe overflow?
\item beaming towards us?
\item covered by one or more survey(s)?
\item detectable by the survey(s) it is covered by?
\end{enumerate}

We deem the small amount (usually under 0.1\,per cent) of accretion-induced collapse NSs and bound systems that are undergoing Roche lobe overflow (RLOF) as non-detectable. The former (a) is not reliably modelled (see Section 2.5 of \citealt{Song2025}) and the latter (b) would quench the pulsar emission. For simplicity, we do not consider wind or disk accretion. We also ignore NS and BHs that are the products of  stellar mergers (which make up less than 1\,per cent of all compact objects formed).
For point (c), like \citealt{Song2025} (2.7.3) we calculate the beaming fraction of the pulsar from \cite{Tauris1998}, which is dependent on pulsar period only. We draw a random number between 0 and 1 to emulate the random alignment of the pulsar beam and the Earth, and if this number is less than the pulsar's beaming fraction, we consider it as detectable. 

\cite{Titus2020} were able to avoid point (d) by only using the M06 survey, which covers the entirety of the SMC. In \autoref{properties:spatial}, we find that our knowledge of the true spatial distribution of the SMC radio pulsars is very limited, and thus we take a basic 2D approach. We simplify the visible dwarf galaxy as a 10 square degree area disk on the sky. We find in \autoref{surveys} that M06 covered 100\,per cent of this area, while T19 covered 27\,per cent and C24 22\,per cent.  We determine whether a pulsar is within a survey's footprint by drawing a number 0--1 and testing whether it is less than the survey's coverage fraction. This draw assumes a (simplified) constant distribution of non-escaped pulsars over the disk when observed.

We can assume the same for pulsars at birth, assuming isotropic birth kicks do not change the constant spatial distribution over the disk. Then, we run a simple check to determine whether a significant fraction of the pulsars may have escaped the observed 2D area. We draw a random number between 0 and $\sqrt{1}$ to set how far from the centre of the visible disk a pulsar is born, which is consistent with our assumption of a constant spatial distribution of pulsar birth positions in 2D. We calculate the distance travelled over the pulsar lifetime due to its birth kick (provided by \compas{}), which may have been in any (3D) direction on a sphere from its birth site. We multiply the distance by $\sqrt{\frac{3}{2}}$ to obtain the projected distance on the observed disk area. If a pulsar ever reaches the radius of the observed disk (about 1.9\,kpc) and its birth kick velocity is larger than the escape velocity, we count it as escaped and therefore non-detectable.
To calculate the escape velocity of the SMC at this radius, we used the stellar and dark matter density profile from \cite{DeLeo2024}, resulting in an enclosed stellar mass of (2.5$\pm0.4)\times10^8$\msun{} and dark matter mass of (6.1$\pm0.4)\times10^8$\msun{} (J.~Read, private communication), giving an escape velocity of 63$\pm3$\kms{}, which compares well to the 50\kms{} from \cite{Stanimirovic1999} from HI measurements. 
\cite{Titus2020} ignored the potential escape of pulsars from the SMC.

The final point, (e), compares the radio flux density of the pulsar (its attributed radio luminosity divided by the distance to the SMC squared, i.e. 60$^2$\,kpc$^2$, \citealt{Karachentsev2004}) and the minimum detectable flux density for a given survey (calculated with  \autoref{eq:radiometer}, explained in \autoref{surveys}). There is only one term in \autoref{eq:radiometer} that is also pulsar-dependent: the effective, or observed, duty cycle $\delta_{\text{obs}}$. We use, from \cite{Cordes2002}: 
\begin{equation}
\label{eq:pulse-width}
    \delta_{\text{obs}} = \sqrt{ 
                                \delta_{\text{intrinsic}}^2 + \frac{t_{\text{DM}}^2 + t_{\text{scatter}}^2 + t_{\text{samp}}^2}{P}
                                } \space\text{.}
\end{equation}
We fit a log-normal distribution to about 1000 FWHM duty cycle measurements from \cite{Posselt2021}, made with MeerKAT at L-band (ignoring scattered pulsars),  with the following parameters: shape $=$ 0.912, location $=$ 0.2345, and scale $=$ 1.9612. We draw an intrinsic duty cycle at 50\,per cent of the pulse peak, $\delta_{\text{intrinsic}}$, for each pulsar, from the fitted distribution. We deliberately do not introduce a dependence on  the period $P$, as this relationship is very weak and scattered, and the pulsar beam orientation (with respect to the observer) also plays a part which we ignore for simplicity. We find that the simulated distribution of duty cycles is very similar to that of the ATNF pulsar catalogue version 1.7, and that the known extragalactic pulsar duty cycles are within the distribution.  We found the number of pulsars detected in model A increased by a factor of about 1.5 when using duty cycles of 4--7\,per cent instead of 2--3\,per cent.
We then draw a dispersion measure (DM) for each pulsar from a log-normal distribution, based loosely on the 14 known pulsar DMs, with the following parameters: shape $=$ 0.4, location $=$ 0\dmunits{}, and scale $=$ 120\dmunits{}. It peaks at a DM of about 102\dmunits{} with a low density tail at high DMs. We re-attribute a DM of 50\dmunits{} to any pulsar below this chosen minimum\footnote{The \cite{NE2001}, \cite{YMW2016} and \cite{NE2025} electron density models give a MW contribution of 30--43\dmunits{}.}, and similarly we set a maximum of 350\dmunits{}, leading to a small overdensity of simulated pulsars with these DMs. We then calculate the DM smearing time $t_{\text{DM}}$ in a frequency channel of the relevant survey (\autoref{tab:survey-parameters}) according to \citealt{handbook} (p.109), like \cite{Titus2020}. We find that using this drawn DM or a fixed median DM, or no DM smearing at all does not influence results strongly: few of our simulated pulsars are smeared out of detection as the frequency channels used in these surveys are sufficiently narrow for their DM and period range.
The pulse smearing time due to scattering is given as $t_{\text{scatter}}$, calculated with the \cite{Bhat2004} relationship which is only dependent on the observed frequency and the drawn pulsar DM. Since the scattering of known SMC pulsars is not strong \citep{Johnston2021,Carli2024b}, we do not include an error on this smearing time. We also do not find scattering influences our results significantly.
Finally, $t_{\text{samp}}$ is the sampling time of the relevant survey (see \autoref{tab:survey-parameters}) which is only relevant at very small periods (see \autoref{fig:survey-sensitivities}).

\begin{landscape}
\begin{table}
\caption{The results of each \compas{} and SFH model as described in \autoref{COMPAS:results}. The likelihood is described in \autoref{COMPAS:results:ppdot}. The beaming  acceptance step and  the mass scaling factor are described in \autoref{COMPAS:post-processing-params}.}
\label{tab:compas-postproc-results}
\resizebox{\linewidth}{!}{
    \
\begin{tabular}{ccccccccccc}
\hline
\textbf{\begin{tabular}[c]{@{}c@{}}\compas{} and\\ SFH\\ models\end{tabular}} & \textbf{A1} & \textbf{A2} & \textbf{B2} & \textbf{C2} & \textbf{D2} & \textbf{D3} & \textbf{D4} & \textbf{E3} & \textbf{F3} & \textbf{F4} \\ \hline
\textbf{\begin{tabular}[c]{@{}c@{}}Mass scaling factor\end{tabular}} & 99.9 & 99.9 & 99.9 & 99.9 & 93.4 & 39.3 & 79.4 & 39.3 & 25.8 & 52.0 \\ \hline
\textbf{Emitting pulsars} & 604 & 979 & 3028 & 1267 & 3993 & 9097 & 4650 & 8071 & 13384 & 6954 \\ \hline
\textbf{Detected by M06} & $2^{+1}_{-2}$ & $3^{+1}_{-2}$ & $4\pm2$ & $5\pm2$ & $5^{+3}_{-2}$ & $12^{+3}_{-4}$ & $7^{+2}_{-3}$ & $10\pm3$ & $16\pm4$ & $10^{+3}_{-4}$ \\ \hline
\textbf{Detected by T19} & $1\pm1$ & $1\pm1$ & $2^{+2}_{-1}$ & $2^{+2}_{-1}$ & $3^{+1}_{-2}$ & $6^{+2}_{-3}$ & $3^{+2}_{-1}$ & $5\pm2$ & $8\pm3$ & $5\pm2$ \\ \hline
\textbf{Detected by C24} & $1^{+0}_{-1}$ & $1\pm1$ & $2\pm2$ & $2^{+2}_{-1}$ & $3^{+1}_{-2}$ & $6\pm2$ & $3^{+1}_{-2}$ & $5\pm2$ & $8\pm3$ & $4^{+3}_{-2}$ \\ \hline
\textbf{Total detected} & $3^{+1}_{-2}$ & $5\pm2$ & $8\pm3$ & $9\pm3$ & $11^{+3}_{-4}$ & $23^{+6}_{-5}$ & $13\pm4$ & $20\pm4$ & $32^{+7}_{-6}$ & $19^{+5}_{-4}$ \\ \hline
\textbf{\begin{tabular}[c]{@{}c@{}}Total detected\\ (binaries)\end{tabular}} & $0^{+1}_{-0}$ & $0^{+1}_{-0}$ & $1\pm1$ & $1\pm1$ & $0^{+1}_{-0}$ & $1^{+2}_{-1}$ & $1\pm1$ & $1\pm1$ & $2^{+1}_{-2}$ & $1\pm1$ \\ \hline
\textbf{\begin{tabular}[c]{@{}c@{}}Likelihood of known\\ population drawn \\ from simulated \\ detectable population\end{tabular}} & $-23.3\pm0.8$ & $-23.5\pm0.8$ & $-25.4\pm0.9$ & $-35.8\pm1.2$ & $-18.7\pm1.0$ & $-18.2\pm0.9$ & $-18.6\pm1.1$ & $-16.7\pm0.8$ & $-17.9\pm0.9$ & $-17.1\pm0.8$ \\ \hline
\textbf{\begin{tabular}[c]{@{}c@{}}Beaming acceptance\\ fraction\end{tabular}} & 21\,per cent & 21\,per cent & 14\,per cent & 27\,per cent & 15\,per cent & 15\,per cent & 15\,per cent & 15\,per cent & 15\,per cent & 15\,per cent \\ \hline
\begin{tabular}[c]{@{}c@{}}\textbf{Escaped pulsars}\\(out of the detected total)\end{tabular} & $0^{+1}_{-0}$  & $0^{+1}_{-0}$  & $2^{+1}_{-2}$  & $1\pm1$ & $2^{+2}_{-1}$  & $5^{+3}_{-2}$  & $3^{+1}_{-2}$  & $4\pm2$  & $7\pm3$  & $4\pm2$  \\ \hline
\textbf{\ldots{} full range} & 0--3 & 0--2 & 0--5 & 0--5  & 0--6 & 0--14 & 0--7 & 0--9 & 1--15 & 0--10 \\ \hline
\end{tabular}
}
\end{table}
\end{landscape}

\newpage
\begin{landscape}
    
\begin{table}
\caption{The results of each \compas{} and SFH model as described in \autoref{COMPAS:results} including dead or too efficient pulsars. The  NS formation rate calculation is described in \autoref{COMPAS:results:number-rate-ages-SFH}. The methods to count HMXBs and single massive stars are described in \autoref{COMPAS:results:binaries}.}
\label{tab:compas-postproc-results-with-dead-NSs}
\resizebox{\linewidth}{!}{
    \
\begin{tabular}{cccccccccc}
\hline
\textbf{\begin{tabular}[c]{@{}c@{}}\compas{} and\\ SFH models\end{tabular}}      & \textbf{A2} & \textbf{B2} & \textbf{C2} & \textbf{D2}          & \textbf{D3} & \textbf{D4}  & \textbf{E3} &  \textbf{F3} & \textbf{F4}    \\ \hline
\textbf{\begin{tabular}[c]{@{}c@{}}Mass scaling factor\\ (no output reusing)\end{tabular}} & 6.7 & 6.7 & 6.7   & 6.2          & 2.6 & 5.3  & 2.6 &  1.7 & 3.5    \\ \hline

\textbf{\begin{tabular}[c]{@{}c@{}}NSs formed\\in the last 200\,Myr\end{tabular}} & $22\times10^{3}$  & $21\times10^{3}$  & $21\times10^{3}$    &   $24\times10^{3}$ & $56\times10^{3}$ & $27\times10^{3}$   & $52\times10^{3}$ & $81\times10^{3}$   &  $40\times10^{3}$  \\ \hline

\textbf{\begin{tabular}[c]{@{}c@{}}Waiting time to form a NS\\ in last 200\,Myr\end{tabular}} & $9.0\times10^{3}$\,years & $9.7\times10^{3}$\,years & $9.6\times10^{3}$\,years  & $8.4\times10^{3}$\,years & $3.6\times10^{3}$\,years & $7.3\times10^{3}$\,years  & $3.8\times10^{3}$\,years  & $2.4\times10^{3}$\,years & $5.0\times10^{3}$\,years  \\ \hline

\textbf{\begin{tabular}[c]{@{}c@{}}HMXBs\end{tabular}}  & 64$\pm7$ & 63$\pm$7 & 39$\pm$5    &     $44\pm6$                   &        $122\pm9$        &  $60\pm6$  & $109\pm8$ & $167\pm9$  & $89\pm8$  \\ \hline

\textbf{\begin{tabular}[c]{@{}c@{}}Isolated massive\\stars ejected  \\from NS binaries\end{tabular}} & $587\pm23$ & $792\pm26$ & $797\pm26$    &    $632\pm23$                   &          $1119\pm25$      &  $733\pm23$  & $1157\pm28$  & $1751\pm25$  & $1193\pm25$  \\ \hline

\end{tabular}
}
\end{table}

\end{landscape}

\subsection{Results}
\label{COMPAS:results}

    \subsubsection{Star Formation History}
    \label{COMPAS:results:number-rate-ages-SFH}

    We find that our choices of SFH do not have a strong influence on the real NS age distribution (including non-emitting ones). The percentage of simulated NSs younger than 200\,kyr remains at 0.3\,per cent irrespective of the model and SFH, 
        while about 90\,per cent are older than 8\,Myr (about twice the maximum characteristic age of the known pulsars in the SMC, see \autoref{fig:ppdot-simulated}).   
    This is particularly striking in that the flat SFH 1 of model A did not significantly change the emitting pulsars' ages compared to A2, where one would  expect more young pulsars due to its 15--39\,Myr ago SFR peak (see \autoref{tab:sfhs} and \autoref{fig:sfh}). The same conclusion can be drawn from D2, D3 and D4, which have the same distribution of young emitting pulsar ages.
    Indeed, the range of possible lifetimes of the progenitor stars is so large in our simulations that the specific timing of a burst of SF within those lookback times does not matter: as long as there is strong star formation in this range, there will be recent supernovae. The binary formation lookback time of an emitting NS less than 200\,kyr of real age is about $30\pm15$\,Myr ago in all of our models (mean and standard deviation).
    In the case of NSs less than 8\,Myr old, this mean only shifts a few Myr further into the past, which is a narrower time range than any potentially NS-forming SF peak in \autoref{fig:sfh}.
    \cite{Schurmann2025} comes to a similar conclusion that a bursty SFH is not strictly needed in their simulations to reproduce HMXBs (nevertheless, \citealt{Antoniou2019} observationally associates them to a SF event about 40\,Myr ago).
    We do detect a difference between the same \compas{} models when varying the SFH: when applying \citealt{Harris2004}'s SFH  3 on model D, emitting  pulsars are 15\,per cent more likely to have a progenitor born 33.4--53.1\,Myr ago than \citealt{Rubele2015}'s D2 and D4, where that 15\,per cent of NSs shifts to the 21.1--33.4\,Myr ago range, as expected from \autoref{fig:sfh}.  

    The SFH models predict a SFR of at least 0.05\msun{}\,yr$^{-1}$ between 10 and 60\,Myr ago, which is 5\,per cent of the Milky Way's rate then \citep{Zari2023}, thus at least 5 (and up to 30, using SFH 3 without errors) times stronger than expected based solely on their stellar mass ratio (see \autoref{intro:sf} and \autoref{tab:ratios}). As we will show in the next sections, the star formation models with the most mass formed (3 and 4 in \autoref{tab:sfhs}) can reproduce the young SMC pulsar population we detect today, while changes in how pulsars evolve in the models strongly influence the number of pulsars detectable and above the death line (\autoref{COMPAS:results:ppdot}), and the IMF changes the amount of NSs formed (\autoref{COMPAS:results:metallicity}). 
    We do not try the \cite{Rubele2018} SFH because its strongest SFR peak is 3--15\,Myr ago, where only a few\,per cent of emitting pulsar progenitors are born in our models (most progenitors born at that lookback time have not gone supernova yet); and it has a smaller total stellar mass formed than the other two models. It has also not been used in previous simulations (\autoref{previous-pop-simulations}). However, given its larger spatial coverage  and improved methods compared to \cite{Rubele2015}, we believe it should be employed in future population simulations.

    We calculate the NS formation rate of all of our models by counting all the (dead or emitting) neutron stars\footnote{Except through stellar mergers or accretion-induced collapse, and ignoring the second NS in DNSs (\autoref{COMPAS:results:binaries}), all of which are a negligible fraction. We also apply  mass scaling (see \autoref{COMPAS:post-processing-params}).} formed in the last 200\,Myr. They are shown in \autoref{tab:compas-postproc-results-with-dead-NSs}: SFHs 3 and 4 match reasonably well the theoretical minimum NS-forming SN rate of 1 per 3000\,yr derived in \autoref{intro:birth:SNRs}. None of the models exceed the SMC supernova rate of 1 per 1200\,yr updated by \cite{Leahy2022}, which includes BH and white dwarf formation. We thus resolve the previous disagreement where radio pulsar luminosity based rates exceeded supernova rates in the SMC (\autoref{previous-pop-simulations}). 

    The SFH models have large errors and do not always overlap (\autoref{fig:sfh}), which may be driven by their different observational and modelling methods. Since we are able to successfully  (\autoref{COMPAS:results:preferred-model}) employ both SFH models 3 \citep{Harris2004} and the half as massive SFH 4 \citep[][maximum error range]{Rubele2015}, we conclude that this study is not able to shed any more light in which model is correct for the SMC. We discuss the \cite{Titus2020} chosen SFH model in \autoref{COMPAS:results:comparison}.
    Finally, SFHs 1 and 2 produce less than the known number of radio pulsars when subtracting the (simulated) escaped pulsars from the total detected, across all models (see next section for the variations between models). We conclude that these two SFHs have too little total stellar mass formed to match the supernova rates and the known rotation-powered radio pulsars.
    The HMXB population simulations listed in \autoref{COMPAS:post-processing-params} do not provide NS formation rates.

    \subsubsection{The $P$-$\dot{P}$ diagram}
    \label{COMPAS:results:ppdot}
    
    In models A, B, C and D, we try different birth magnetic field distributions and magnetic field decay timescales to evaluate their influence on the  $P$-$\dot{P}$ distribution of the simulated pulsars. 
    The magnetic field decay has the largest influence on the credibility of our pulsar evolution parameter choices. We find that a short decay time of 1\,Myr means that a large proportion of the pulsars end their strongly decelerating phase so soon that their periods may remain too short (less than 200\,ms), even at large characteristic ages and small period derivatives. It is possible that such pulsars exist in the Magellanic Clouds, but the (currently small) detected sample is rather evenly distributed around a constant magnetic field of about $10^{12.2}$\,G (\autoref{fig:ppdot}), thus there is no evidence of magnetic field decay in both Clouds. Therefore, we decide not to use \citealt{Song2025}'s fast 1\,Myr decay but a milder 10\,Myr timescale, which has a smaller excess of such low period derivative, normal period pulsars (see \autoref{fig:ppdot-simulated}). Longer decays are also possible, since none of the known SMC radio pulsars have a characteristic age over 10\,Myr. Like us, both the SMC and Galactic models of \cite{Titus2020} and \cite{Song2025} are unable to strongly constrain the decay parameter.
    Similarly to the aforementioned Galactic model, we find that a long decay timescale fits our young population, but it is possible that if an older population was detected like in the Milky Way, the pulsars would further depart from a constant magnetic field evolution on the $P$-$\dot{P}$ diagram.

    In Section 2.4 of \cite{Song2025}, the authors discuss the various studies that have tried to determine this timescale on a pulsar population level but found no consensus. Recent work that includes magnetosphere theory has found values in the range of 1--10\,Myr \citep[e.g.][]{PardoAraujo2025} which matches our models. While a true decay of the magnetic field is theoretically possible \citep[see references in section 2.3 of][]{Song2025}, the `decay' we use  is a simplification that encompasses and emulates several covariant possible effects, which all influence how a pulsar moves on the $P$-$\dot{P}$ diagram as it ages. First, the angle between the rotation axis and the magnetic field orientation of a pulsar may reduce during its lifetime, but the timescale and extent of this evolution remains uncertain \citep[][section 5.5]{Johnston2023}.
     In the \compas{} prescription, the spin-down torque is proportional to this angle and the magnetic field strength. This degeneracy allows changes in inclination to be represented phenomenologically through the evolution of an effective magnetic field without explicitly evolving the inclination angle. Like \cite{Song2025}, we set this angle as 90\textdegree{} (orthogonal rotator). Indeed, population synthesis studies suggest that pulsars born with larger inclination angles may be preferentially represented among detectable pulsars \citep{Johnston2020,Dirson2022}.
    Finally, the braking index of the SMC pulsars, which we keep at 3 (purely dipole braking), may differ from this value from pulsar to pulsar due to other braking processes  and also evolve during their lifetime \citep{Parthasarathy2020,Lower2021,Vargas2025}.
    A range of braking indices or magnetic field decay timescales can also mimic a wide range of birth magnetic fields, especially for an old observable pulsar population like the Milky Way's \citep{Johnston2017}. We thus narrow our range of birth fields slightly from the preferred \cite{Song2025} PN1-B1-D4 model to match the spread of the SMC's small, young sample (but not the LMC's, see \autoref{fig:ppdot}), but again we cannot exclude a larger range of birth magnetic fields. A physical model linking the stellar progenitor properties to the neutron star would solve this issue.
    A narrow range of birth magnetic fields combined with a short magnetic field decay (model C) means that the longest period known SMC pulsars are entirely missed by the simulation, since the pulsars do not have enough time to decelerate before their magnetic field decays.  Generally, both parameters influence where the simulated pulsars are respective to the death line, and have a large impact on the number of emitting pulsars. For example, using the same SFH 2, long decay timescale model B allows emitting pulsars to slow down for longer before they switch off, resulting in an older emitting population and almost tripling the number of emitting pulsars compared to A and C (\autoref{tab:compas-postproc-results}).  
      
    To assess models A, B, C, and D's performance against the known SMC pulsars, we use a likelihood approach. We take the base 10 logarithm of the simulated detectable radio pulsar\footnote{Not mass scaled, i.e. the data are 40--100 times bigger than the simulated detectable population, see \autoref{tab:compas-postproc-results}.} periods and period derivatives. Then we calculate their Gaussian Kernel Density Estimation (KDE) in log $P$-$\dot{P}$ space; and how dense the KDE model is where the real observed radio pulsars (using \textsc{scipy}: \citealt{SciPy}). Once we have these log PDF values of the known pulsars (in our simulated detectable log $P$-$\dot{P}$ distribution), we sum them to obtain their log likelihood. We can use that value to compare how likely the 14 real radio pulsars are to be drawn from our simulated distributions, where the least negative likelihood means the model is performing better. 
    Models A, B and C have significantly worse likelihood values than model D because of their combination of shorter magnetic field decay and/or larger birth magnetic field range. 
        
    We found that an important factor in the number of detectable pulsars is the `beaming acceptance fraction' of \autoref{tab:compas-postproc-results}. Models with longer magnetic field decays allow for pulsars to decelerate for more of their emitting lifetime, meaning that they can reach longer periods. Because we use the pulsar's rotation period to determine its beaming fraction (\citealt{Tauris1998}, \autoref{COMPAS:post-processing-params}), longer period pulsars have a higher chance of missing the Earth, which means that short decay timescales (which keep pulsars fast) greatly increase the beaming acceptance fraction. This is the most significant `gate' to detectability (gate (c) in \autoref{COMPAS:post-processing-params}), and our best performing models (in terms of likelihood) find that 15\,per cent of pulsars are beaming towards us. Longer magnetic field decays would not influence this strongly as most simulated detectable pulsars are younger than 10\,Myr.

    The latter effect is due to our applying the radio luminosity law of \cite{Szary2014}, where luminosity (as observed today) is drawn independently of any parameter; but extremely `efficient' radio pulsars, i.e. converting more than 1\,per cent of their spin-down energy into radio emission today, are considered non-emitting (see \autoref{COMPAS:post-processing-params}). These pulsars tend to be near the death line, since it mostly affects systems with low spin-down energy (see Figure 5 of \citealt{Szary2014}). Converting the MC surveys' current sensitivity limits (\autoref{fig:survey-sensitivities}) using their equation (2), we find that the minimum radio luminosity detectable is just under $10^{30}$\,erg\,s$^{-1}$,
    meaning that only pulsars with spin-down luminosities 100 times larger than this can be detected. This translates to a clearly visible  spin-down luminosity limit just under $10^{32}$\,erg\,s$^{-1}$ on \autoref{fig:ppdot} and \autoref{fig:ppdot-simulated} which we henceforth call the `Szary cut-off'. This cut-off also explains the limit in real known MC pulsar ages in \autoref{properties:ages}: in our simulations, there are plenty of low spin-down pulsars ($\dot{E} < 10^{30}$\,erg\,s$^{-1}$) in the SMC, but they are not detectable at this distance. Further, it eliminates the possibility of detecting very long period pulsars, which simplifies the issue of finding such signals with FFTs (\autoref{surveys}).
    We compare the effects of this luminosity model with other works in \autoref{COMPAS:results:comparison}, where we find that it is essential in fixing the NS birth rate and known pulsar luminosity inconsistencies in previous simulations (\autoref{previous-pop-simulations}).

    We can apply the `Szary cut-off' to the known radio-emitting MW pulsar population\footnote{ We select radio-emitting MW pulsars with measured period derivatives and without a Globular Cluster association in the ATNF pulsar catalogue version 2.8.0 using \texttt{psrqpy}.}  and calculate a KDE model of its $P$-$\dot{P}$ distribution to test against the 14 known SMC radio pulsars as above. We obtain a log likelihood of $-25.1$ for the SMC pulsars against the Milky Way cut-off KDE, which is within the range of log likelihoods computed for our models. Interestingly, if we draw 14 known MW pulsars from the selection, their log likelihood is consistent\footnote{100 draws result in a log likelihood of $-26.0\pm3.4$.} with that of the SMC pulsars. This signifies that once the `Szary cut-off' is applied, the currently known SMC pulsar population is consistent with that of the MW in the $P$-$\dot{P}$ space, i.e. it is not younger. 


    \subsubsection{Binaries}
    \label{COMPAS:results:binaries}

    All models have a number of detectable pulsars in binary systems consistent with 1, which matches the only known extragalactic binary pulsar \fortyfive{}, and resolves the previous discrepant prediction (from \citealt{Titus2020}, \autoref{previous-pop-simulations}) that most SMC pulsars should be in binaries. We explain how this was resolved in \autoref{COMPAS:results:comparison}. For all SMC metallicity and Kroupa IMF models, we find that 45--60\,per cent of binary pulsar companions are massive main sequence stars, like the known system. The next most likely companion is Carbon-Oxygen White Dwarfs (COWDs, 20--40\,per cent).
    When including dead neutron stars, these companion types swap ranks as more of the MS stars have gone supernova. Across all models (which have varying kick distributions) about 80\,per cent of NSs in bound systems have been formed through USSN (50--60\,per cent) and ECSN (10--20\,per cent); while over 90\,per cent of unbound NSs have formed through a CCSN. \cite{Schurmann2025} also found a large fraction of their bound systems had undergone stripped supernovae. For ECSN, this is due to their lower\footnote{In Kroupa IMF, SMC metallicity models A,C, and D that are based on \cite{MandelMuller2020}, ECSN kicks are of the order of 10\kms on average while CCSN are closer to 100\kms.} kicks that are less likely to disrupt the binary. \compas{} labels as a USSN some SN that are just stripped\footnote{Any supernova from a helium star in a binary that experiences case BB mass transfer.}, and their kicks magnitudes appear largely similar to CCSNe in  models A,C, and D that apply the \cite{MandelMuller2020} prescription: we suppose these systems are remaining bound because they were close binaries pre-SN.
    Detectable pulsars in binaries show up at the full range of periods in our models, often at orbital periods of the order of half a day to a few tens of days that can be measured through a pulsar timing campaign (and not prevent detection in surveys).
    Since we do not track stellar rotation and magnitude, we apply a simplified count of `HMXB' systems\footnote{We checked that the average overlap between `HMXBs' and detectable binary pulsars is always well under 1 system in our model draws.} in our simulations as NSs (emitting or not) with main sequence companions heavier than 5\msun{} and orbits shorter than 1000\,days, i.e. a simplification of the BeXRBs (no wind or disk accretion is considered). Most models (except for C2 and D2) have about enough simulated `HMXBs' to reproduce the observed systems, but only models D3, E3, F3 and F4 can also cover the scenario where a large portion of the observed candidates are bona fide NS HMXBs not beaming in our direction (\autoref{tab:ratios} and \autoref{tab:compas-postproc-results-with-dead-NSs}). This helps confirm that despite large uncertainties in the amount of emitting pulsars described in the previous section, SFHs 1 and 2 are not adequate to reproduce the known NS population of the SMC: it is under-representing its SN rate and detectable pulsar number in \autoref{COMPAS:results:number-rate-ages-SFH}, and the HMXBs here.
    
    The variation in the number of HMXBs per model are attributable to a combination of the kick distribution and the chosen stellar binary accretion efficiency. 
    For example, models B2 and C2 have the same SFH and accretion efficiency but a different birth kick model (\autoref{tab:compas-params}). While B2's CCSN kicks are thrice as large as C2's on average, its USSN and ECSN kicks are lower, which helps the HMXBs stay bound. In B2, 15\,per cent of the HMXBs come from the CCSN channel, while it is 30\,per cent in C2. Overall, this results in B2 having more HMXBs. Neither kick model stands out as wrong in our limited binary study, so we decide to use a physically motivated, recently updated prescription where the kick scales with ejecta mass (\citealt{MandelMuller2020}, as recalibrated by \citealt{Disberg2026}).
    Accretion efficiency also influences the kick distribution through the SN progenitor masses in binary interactions: for example, models A2 and C2 have similar CCSN kick distributions, but their USSN and CCSN kick distributions differ (even though they have the same SFH and kick model).

    We tested several accretion efficiency prescriptions, which yielded different companion mass distributions, but none that quite matched the known SMC HMXB companion masses. We approximated the HMXB companion masses by taking their range of possible spectral types (without luminosity class) from \cite{Coe2015a} and converting them into a mass with error using \cite{ZamsSpectralMass}. For the few systems that have mass measurements from orbital parameters, we used their measurement and error directly \citep{Falanga2015,Coe2015a,Tsygankov2017}. We find that the fixed high accretion efficiency (used in \citealt{Vinciguerra2020} and \citealt{Schurmann2025}) and the physically motivated `HAMSTARS' prescription \citep{Lau2024}  both result in a small amount of additional heavy companion masses. However, none of the models returns the significant expected population of HMXB MS companions with masses around 10\msun{} or more (at orbital periods around a few tens to a hundred days), as most of them remain near 5--6\msun{} (and larger MS companion masses are at larger orbital periods). We do not investigate this as reproducing HMXBs is not the aim of our models, but we suppose that crude estimates of their mass through magnitude and the lack of a detailed model of HMXBs may be at fault.
    However, restricting ourselves to the orbital period - eccentricity plane, we find that our simulated HMXBs' distribution match the parameters of the known HMXBs and \psrfortyfive{} across all models\footnote{With the ad-hoc kick distribution model D performing worst.}. In preferred model D3 (\autoref{COMPAS:results:preferred-model}) the known HMXBs are in an area of the parameter space where there are ECSNe-formed simulated systems (see \autoref{properties:kicks}). Also, there is a possibility that a large fraction of the HMXB candidates (that do not have a NS period, see \autoref{tab:ratios}) have a black hole as the accretor (\autoref{intro:birth:kicks}), which we do not retrieve from our models.

    We also count the number of NSs (selected as detailed in \autoref{COMPAS:post-processing-params}) that have separated from a Main Sequence companion with a mass larger than 8\msun{}.
    \cite{Schurmann2025} only get about 200 such stars 
    which seems to match observations \citep{DorigoJones2020,Phillips2024}, but our numbers are much larger (see \autoref{tab:compas-postproc-results-with-dead-NSs}).
    This discrepancy may result from our simplified approach to NS and massive main sequence stars binaries\footnote{For example, \citealt{Schurmann2025} uses a lower accretion efficiency for the most massive stars.}, our fully binary sample (see next section), but also from observational biases such as massive stars being embedded in obscuring star formation regions \citep{Schootemeijer2021} or an observational bias against slow moving systems \citep{Phillips2024}. We do not study the velocity distribution of these separated stars for simplicity.
  
    All combinations of \compas{} model and SFH have of order 0.1\,per cent of NSs (emitting or not) in bound DNS systems.
    Therefore, when calculating the NS birth rates in \autoref{tab:compas-postproc-results-with-dead-NSs}, we ignore the insignificant contribution of DNSs, that are thus counted as 1 NS. For the SMC-metallicity, Kroupa IMF, strongest likelihood model D (see previous section), across all SFHs, for a total bound binary fraction of 5--6\,per cent, NSs make up about 1--2\,per cent of all companions to (emitting or dead) NSs.
         On the other hand, NSBH systems are more common than DNSs in all models. For example, in model D: 13--16\,per cent of (emitting or not) NSs in binaries have a BH companion, depending on the SFH used.

    \subsubsection{Metallicity}
    \label{COMPAS:results:metallicity}

    The SMC's metallicity is approximately 20\,per cent of the Milky Way's, though this can vary from 10--40\,per cent depending on the SMC region \citep[][]{Lah2024}, and most of the star formation has happened at $Z\simeq0.008$ \citep[][Figure 19]{Harris2009}, double the value commonly used in simulations (including ours). To test the effect of metallicity on our models, we change the metallicity of model D3 to a Milky Way-like value (the \compas{} default $Z=0.0142$, \citealt{Asplund2009}) in model E3, keeping all else equal. 
    Within COMPAS, the aspect that is most sensitive to metallicity is the mass-loss rates for massive stars \citep{Merritt2026}, although other aspects of stellar evolution such as the radial evolution and evolutionary timescales also depend on metallicity \citep{Hurley2000,COMPAS-I}.  
    We do not track stellar rotation for simplicity.

     We first compare the mass loss that the NS progenitors experience between the Zero-Age Main Sequence and the supernova, in the different models. We find that the (emitting or dead) NS progenitors of model E3 have systematically lost more mass than those of model D3, as expected. There is less variation in the mass loss distribution between models that have the same metallicity (but a different SFH, IMF, or accretion efficiency). Further, the ZAMS masses of the NS progenitors are slightly (about 10\,per cent) more massive in the higher metallicity model E3, while they are similar for all other models with a Kroupa IMF. This is a known effect resulting from the stronger mass loss experienced by massive stars at higher metallicity before the supernova explosion \citep{Ibeling2013}. 
     
        We know that more massive stars have shorter lifetimes \citep{ssebook}. Therefore, it is logical that we find that SN explosions\footnote{Non-delayed, i.e. less than 50\,Myr after stellar birth.} happen about 5\,Myr earlier on average for the higher metallicity model E3 than D3, while models A, B, C and D have similar distributions (for SFH 2). Once again, however, this does not influence the pulsar ages (\autoref{COMPAS:results:number-rate-ages-SFH}).

        The ratio of NSs (65\,per cent) to BHs (35\,per cent) is the same (within 1\,per cent) for all Kroupa IMF models, irrespective of metallicity. However, while preserving this ratio, MW metallicity model E forms 4\,per cent fewer of these compact objects overall than SMC metallicity model D, without taking SFH into account.
        Once SFH 3 is applied, the decrease becomes 12\,per cent for emitting pulsars or 7\,per cent for all NSs. We presume that the low metallicity effect that there are slightly more NSs is due to a combination of longer stellar lifetimes, a higher compact object fraction, and an unchanged NS to BH formation ratio. \cite{Titus2020} did not find that metallicity had a strong impact on their radio pulsar simulation.

        We find the percentage of supernova types producing the NSs is constant between models (at both SMC and MW metallicities), where about 90\,per cent are formed through CCSN and the rest are formed through USSN and ECSN. Therefore, we suppose that for this metallicity difference, the effect of stripping is similar enough to result in about the same percentage of stripped supernovae, though observationally they are less common at SMC metallicity (\autoref{intro:metallicity}), which we cannot explain with our models but has been attempted in others referenced in \autoref{intro:metallicity}. Similarly, we find comparable kick distributions between the two models, which can be expected since they have similar SN progenitor masses. This matches the observation that known NS CCSN kicks in the SMC are not abnormally large (\autoref{properties:kicks}).

        Before applying SFH (i.e. before processing the \compas{} outputs as detailed in \autoref{COMPAS:post-processing-params}),  7\,per cent  of all NS-forming stars undergo their supernova at an older age than 50\,Myr in the MW metallicity model E3, for about 13\,per cent in all SMC metallicity models. These `delayed supernovae' are expected to happen mostly due to stellar mergers (\autoref{intro:birth:SNRs}), but since these are ignored in our analyses, we suppose this increase is caused by the longer stellar lifetimes explained above \citep[as found in][section 4.2]{Zapartas2017}. Once SFH 3 is applied and only emitting pulsars considered, the 6\,per cent increase in the number of delayed supernovae at low metallicity is conserved between models D3 and E3.   A star formation dip 60--100\,Myr ago in the MCs  compared to a stable Milky Way rate then (\autoref{intro:sf}) could however increase the chance of detecting pulsars formed in highly delayed core-collapse supernovae in the MW compared to the SMC, but we do not apply the MW SFH in the simulations.
        Models A, B, C and D (with SFH 2) have fractions of delayed SN varying between 8 and 11\,per cent for their emitting population, demonstrating that variations in pulsar evolution parameters may influence the detectability of these delayed NSs (\autoref{COMPAS:results:ppdot}).
 

        A lot of the low metallicity effects described in \autoref{intro:metallicity} are related to the increased fraction of stars born in binaries. In all models, we assumed a 100\,per cent fraction of stars in binaries, though allowing for very wide systems that effectively evolve like single stars. \cite{Villasenor2025} found that $80\pm8$\,per cent of B stars in the SMC are born in binaries with orbital periods up to 10\,years. When considering longer orbital periods, this fraction becomes larger and may be consistent with our fully binary sample\footnote{\cite{Oller2026} used the Milky Way's lower binary fraction as  their reference and found that they only needed 10\,per cent of single stars in their SMC simulation. All other simulations mentioned in \autoref{previous-pop-simulations} used a fully binary sample except \cite{Liu2023}.}
        . However, we still tried incorporating a 20\,per cent single star sample to our model D3 to gauge its effect, but found it to be negligible. Indeed, a single-star IMF sampling meant that stars are more massive on average, resulting in a 9\,per cent increase of the fraction of stars having a NS remnant. However, the birth kicks are also larger due to a lack of stripped supernovae and ECSNe, therefore a lot of these single-star NSs end up outside the SMC survey area. 

        Another important (but hard to observe) effect related to metallicity is the potential increase in the birth of massive stars, i.e. a top-heavy IMF (\autoref{intro:metallicity}, \autoref{intro:birth:SNRs}). In model F,  we tried a top-heavy power-law IMF with an exponent of $-1.90$ at SMC metallicity, following  \cite{Schneider2018} and \cite{Auchettl2019}, which produces around 10\,per cent more black holes and NSs than the other models. 
        We also find that the ratio of NS to BH compact object remnants goes from 65/35\,per cent to 55/45\,per cent. 
        Neither BH fraction is in agreement with the 25\,per cent for a single-star Salpeter IMF at low metallicity from Figure 5 of \cite{Heger2003}, which we suppose is due to our fully binary simulation. The latter authors do find a more consistent BH proportion of about 40\,per cent for a top-heavy single-star IMF (compared to 45\,per cent in our models).
        There is an approximately 50\,per cent increase in the number of NSs between models D and F (whether emitting or not, when applying SFHs 3 and 4). We do not process black holes, but we can suppose their increase will also be much larger than 10\,per cent once applying SFH. We will show in \autoref{COMPAS:results:preferred-model} that due to large uncertainties in the SMC SFH, we still cannot pin down which global IMF is correct for the SMC.

        Finally, we compare the companions of NSs in bound systems in the low-metallicity and top-heavy models E and F to Kroupa IMF, SMC metallicity model D. While the HMXB count, the binary and DNS fractions, and the companion mass distributions remain fairly stable in all three models (for emitting and non-emitting NSs), both E and F have about 7--8\,per cent more BH companions than D for SFH 3 in their bound systems. While we expected such a result for the top-heavy IMF of F, we do not know why this happens with the MW metallicity model E compared to SMC metallicity model D.  Metallicity has been found to have varying importance in other HMXB simulations (e.g. important in \citealt{Liu2023}, but not in \citealt{Vinciguerra2020}).    
        Overall, since the metallicity effect on our simulations between SMC and MW metallicity are moderate,  we deem the simplification of the SMC environment to a single metallicity a reasonable approximation.

    \subsubsection{Preferred model}
    \label{COMPAS:results:preferred-model}

\begin{figure}
    \centering
    \includegraphics[width=\linewidth]{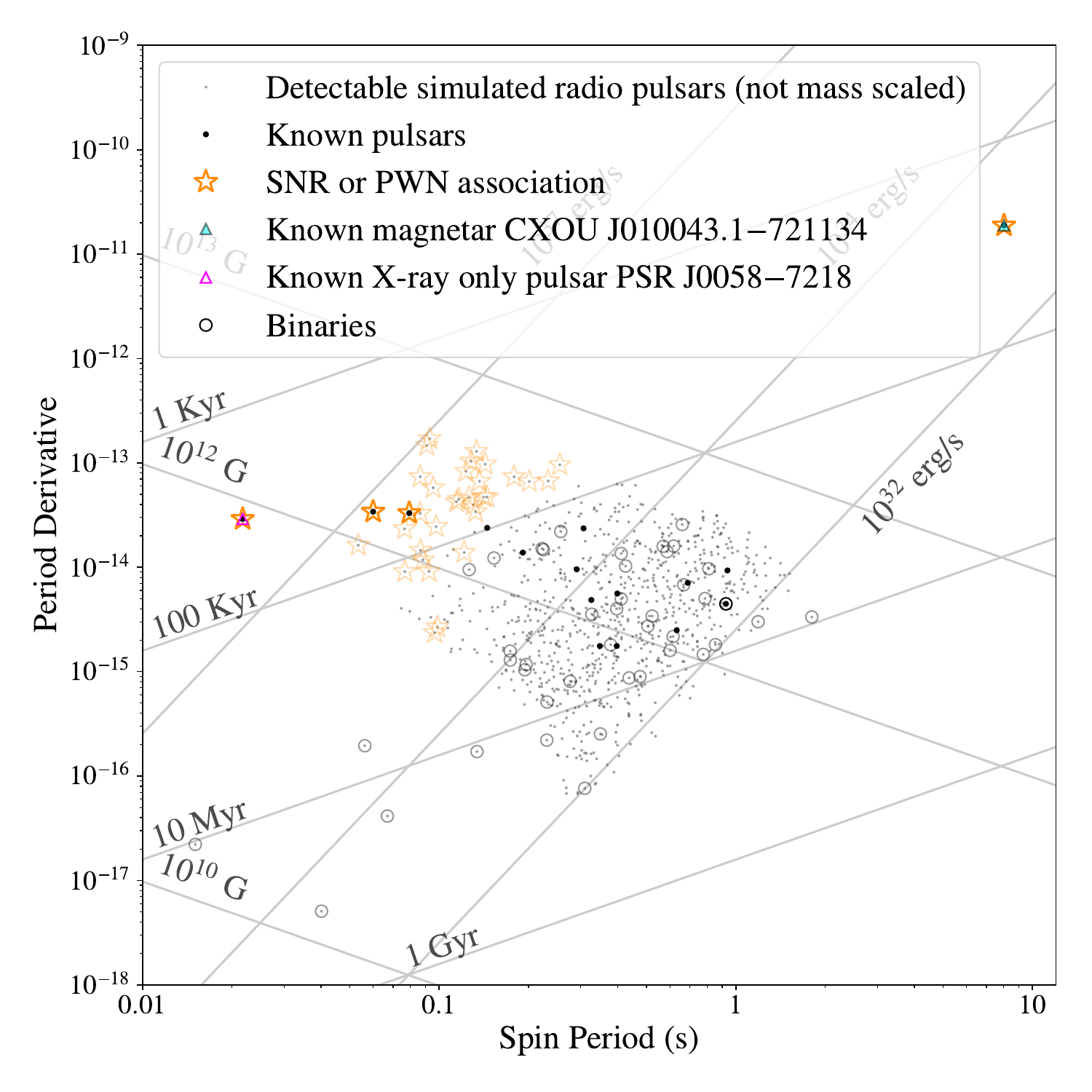}
    \caption{The $P$-$\dot{P}$ diagram of the simulated SMC pulsars detectable by the M06, T19 and C24 surveys of model D3, before performing a random draw that will select about 1 in 39 pulsars (stellar mass scaling, see \autoref{tab:sfhs}). We simply label the simulated pulsars as having a potential SNR or PWN association if their true age is less than 50\,kyr. The distribution of known single and binary radio pulsars matches closely the real detected distribution. }
    \label{fig:ppdot-simulated}
    \end{figure}

    In the previous sections, we have found that SFH models 3 and 4 successfully matched the SN rate (\autoref{COMPAS:results:number-rate-ages-SFH}); that \compas{} models D, E and F reproduce the distribution of the known SMC pulsars on the $P$-$\dot{P}$ diagram (\autoref{COMPAS:results:ppdot}); that MW metallicity model E3 does not produce as many `delayed' supernova remnants compared to D3 (\autoref{COMPAS:results:metallicity}); and that D3, E3, F3 and F4 are the best fit to the known HMXB population (\autoref{COMPAS:results:binaries}). SFHs 1 and 2 produce less than the known number of radio pulsars when subtracting the (simulated) escaped pulsars from the total detected, across all models. On the other side, top-heavy and strongly star-forming model F3 produces more than the total.
    The remaining  models D3 and F4  (by elimination) match the total survey counts when deducting the escaped pulsars (see \autoref{tab:compas-postproc-results}). We now look at individual surveys' counts: in reality, M06 detected five pulsars, T19 found two, and C24 seven. If we distribute evenly (or proportionally to detections) the subtraction of the number of escaped pulsars to the three surveys' simulated detection counts, model F4 fares slightly better and most survey counts are recovered correctly -- the rest are almost recovered within about one count. A more ad-hoc 2:1:0 distribution of the number of escaped pulsars (without error) to M06, T19 and C24 recovers the exact counts. This may encapsulate the fact that M06 covered a large area with a low stellar density, while C24 did not have many beams outside the bar and Wing of the galaxy; thus making up for the fact that we only considered a constant distribution of pulsars over a disk. Other reasons for the C24 counts being slightly underestimated could be: a conservative estimate of its area (see \autoref{surveys}) and its discovery of a pulsar by targeting its PWN. 
    Concurrently, the latter known radio pulsar \thirtyseven{} also has the worst log PDF (see \autoref{COMPAS:results:ppdot}) in D3 and F4's simulated detectable $P$-$\dot{P}$ distributions, as it is rare and thus difficult to randomly select (though this area is populated, see \autoref{fig:ppdot-simulated}).

\begin{figure*}
    \centering
    \includegraphics[width=0.6\linewidth]{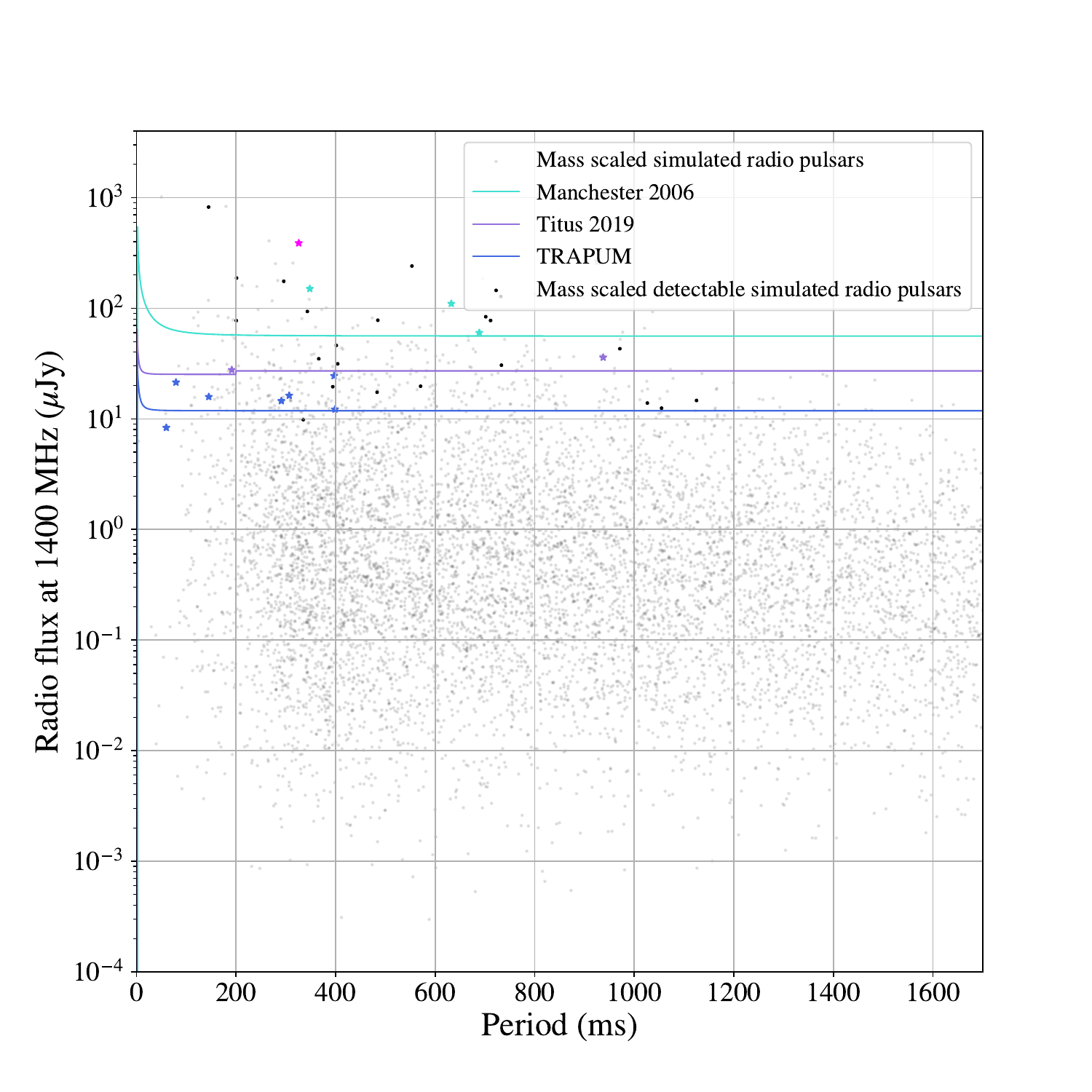}
    \caption{The simulated radio pulsars of D3 compared to the M06, T19 and C24 surveys. The faint point markers represent the total emitting radio pulsars of D3, after a stellar mass scaling draw (39 times more pulsars were simulated). The opaque point markers are the simulated pulsars that made the survey detectability draws described in \autoref{COMPAS:post-processing-params}, i.e. the simulated observable population. The star markers are the known pulsars, coloured by their discovering survey. More details about the plot are given in \autoref{surveys}. }
    \label{fig:survey-sensitivities}
    \end{figure*}

    In the end, we pick model D3 as the preferred model because it better matches the SN rate than model F4 (\autoref{COMPAS:results:number-rate-ages-SFH}). Though model F4 benefits from a more recent SFH model, D3's is better resolved in recent lookback times (\autoref{COMPAS:post-processing-params}). Its simulated pulsars' $P$-$\dot{P}$ distribution and flux-period distributions are shown in \autoref{fig:ppdot-simulated} and \autoref{fig:survey-sensitivities}, respectively. We find that D3's $P$-$\dot{P}$ diagram of emitting simulated pulsars matches very well the real detections without needing to modify \citealt{Song2025}'s Galactic birth period distribution. When inspecting it before applying any detection or galaxy mass-related random draws, there is even one simulated radio pulsar near the very young \psrfiftyeight{} (which is not currently detected in radio pulsations, \citealt{Carli2022}). To be concise, we do not show the $P$-$\dot{P}$ of all emitting pulsars before applying survey cuts and stellar mass scaling. The main difference with \autoref{fig:ppdot-simulated} is that it has overall more pulsars, and pulsars beyond the `Szary cut-off'  ($10^{32}$\,erg\,s$^{-1}$) and down to the death line (\autoref{COMPAS:results:ppdot}). 

    In \autoref{COMPAS:results:binaries}, we stated that our NS formation rates ignored the contribution of the second NS in DNSs due to it being negligible. We note that the number of DNS (regardless of emission state) formed in the last 200\,Myr in the SMC model D3 is only on the order of 50, or a DNS formed every 4\,Myr (in a very small statistics regime). 
    On the other hand, about 500 NSBH systems were formed in the last 200\,Myr in model D3, or about 2--3 per Myr, of which about a tenth contain an emitting pulsar. This is consistent with \autoref{COMPAS:results:binaries}'s statement that in model D, NSs make up about 1--2\,per cent of all companions to (emitting or dead) NSs while BHs are closer to 13--17\,per cent. This difference may be expected based on the literature (see \autoref{intro:metallicity}), but a wide variation between models reduces the confidence of this result (e.g. NSBH numbers are greatly reduced in model B that has high CCSN kicks). Further work is required to predict the rates of compact object mergers in the SMC \citep{Debatri2021}.
                      

    We use model D3 to predict the discoveries of the ongoing MeerKAT UHF-band survey of the SMC, the parameters of which are detailed in \autoref{tab:survey-parameters}. The results of \autoref{tab:compas-postproc-results} are augmented as follows: 51$\pm$7 pulsars are discovered by the survey alone, though the total number of pulsars escaped from the SMC (as defined in \autoref{COMPAS:post-processing-params}) to be removed from all survey detections has grown to 18$^{+5}_{-4}$, of which we can expect a large fraction can be attributed to the UHF survey; and the number of binary pulsars detected by all surveys grows to 4$\pm$2. We also increase the distance of the SMC by an estimate of its depth ($60+7$\,kpc, \citealt{Graczyk2020}) to see its effect on model D3  and find that the flux cuts reject an additional 25\,per cent of pulsars which we deem covariant with the large SFH and IMF uncertainties described in the previous sections.

\subsubsection{Comparison with other pulsar population syntheses}
    \label{COMPAS:results:comparison}

\begin{table*}
\caption{Comparison of the radio pulsar population models presented in \autoref{previous-pop-simulations} with ours.}
\label{tab:radiopops}
\begin{tabular}{cccc}
\hline
     & \textbf{\begin{tabular}[c]{@{}c@{}}\cite{Titus2020}\\ Preferred model\end{tabular}}                                                                                 & \textbf{\begin{tabular}[c]{@{}c@{}}This paper\\ Preferred model D3\end{tabular}}                                                                    & \textbf{\cite{Ridley2010}}                                                                                                                              \\ \hline
\textbf{Total stellar mass formed}                                                             & \begin{tabular}[c]{@{}c@{}}110$\times10{^6}$\msun{}\\(Last 100\,Myr,\\\citealt{Antoniou2010})\end{tabular}                                                                     & \begin{tabular}[c]{@{}c@{}}29.7$\times10{^6}$\msun{}\\(Last 200\,Myr,\\\citealt{Harris2004},\\no uncertainties)\end{tabular}                                                                                & N/A                                                                                                                                                     \\ \hline
\textbf{B field distribution}                                                             & \begin{tabular}[c]{@{}c@{}}Log-normal\\ Mean $10^{12.65}$\,G\\ 0.55\,dex\end{tabular}                                                                     & \begin{tabular}[c]{@{}c@{}}Flat between\\ $10^{11.7}$--$10^{12.7}$\,G\end{tabular}                                                                                & N/A                                                                                                                                                     \\ \hline
\textbf{Birth period distribution}                                                        & \begin{tabular}[c]{@{}c@{}}Gaussian\\ Mean 300\,ms\\ Standard deviation 150\,ms\\ \citep{FaucherGiguere2006}\end{tabular}                                              & \begin{tabular}[c]{@{}c@{}}Gaussian\\ Mean 75\,ms\\ Standard deviation 25\,ms\end{tabular}                                                          & N/A                                                                                                                                                     \\ \hline
\textbf{B field decay}                                                                    & \begin{tabular}[c]{@{}c@{}}Ohmic decay\\ 100\,Myr timescale\end{tabular}                                                                                            & \begin{tabular}[c]{@{}c@{}}Ohmic decay\\ 10\,Myr timescale\end{tabular}                                                                             & N/A                                                                                                                                                     \\ \hline
\textbf{\begin{tabular}[c]{@{}c@{}}$P$-$\dot{P}$ \\ model\end{tabular}}                    & \begin{tabular}[c]{@{}c@{}}Magnetic field braking spin-down\\ No magnetic field inclination\end{tabular}                                                            & \begin{tabular}[c]{@{}c@{}}Magnetic field braking spin-down\\ 90\textdegree magnetic field inclination\\ with respect to rotation axis\end{tabular} & \begin{tabular}[c]{@{}c@{}}Observed period distribution:\\  Log-normal \\ \citep{Lorimer2006}\\ Mean 500\,ms\\$\dot{P}$ not applicable\end{tabular} \\ \hline
\textbf{\begin{tabular}[c]{@{}c@{}}Pulsar \\ luminosity\\ model\end{tabular}}             & \begin{tabular}[c]{@{}c@{}}\cite{FaucherGiguere2006}\\  with $L_{\text{corr}}=0.8$\end{tabular}                                                                           & \cite{Szary2014}                                                                                                                                    & \cite{FaucherGiguere2006}                                                                                                                              \\ \hline
\textbf{NS birth rate}                                                                    & \begin{tabular}[c]{@{}c@{}}Not given (did not give count of pulsars\\ removed by death line)\\ Currently emitting, inside SMC:\\ 1 every 5--6 centuries\end{tabular} & \begin{tabular}[c]{@{}c@{}}1 every \\ $3.6\times10^3$years\end{tabular}                                                                             & \begin{tabular}[c]{@{}c@{}}1 every 4 centuries \\ (in SMC)\\ \\ 1 every 1--2 centuries \\ (including kicked \\ out of SMC)\end{tabular}                 \\ \hline
\textbf{Total emitting pulsars}                                                           & 180$\times10^3$                                                                                                                                                     & 9097                                                                                                                                                & \begin{tabular}[c]{@{}c@{}}110$\times10^3$ in SMC\\ 450$\times10^3$ \\ in and out of SMC\end{tabular}                                                   \\ \hline
\textbf{\begin{tabular}[c]{@{}c@{}}Pulsars beaming\\ in our direction\end{tabular}}       & \begin{tabular}[c]{@{}c@{}}15$\times10^3$,\\  so 8\% of total\end{tabular}                                                                                          & \begin{tabular}[c]{@{}c@{}}15\% of total:\\ about 1.5$\times10^3$\end{tabular}                                                                      & \begin{tabular}[c]{@{}c@{}}11$\times10^3$ in SMC\\ 33$\times10^3$ in and out of SMC\end{tabular}                                                        \\ \hline
\textbf{\begin{tabular}[c]{@{}c@{}}Total/detectable \\ pulsars in binaries\end{tabular}}  & \begin{tabular}[c]{@{}c@{}}4\,per cent\\ 80\,per cent\end{tabular}                                                                                                  & \begin{tabular}[c]{@{}c@{}}5 per cent\\ (both cases)\end{tabular}                                                                                   & N/A                                                                                                                                                     \\ \hline
\textbf{Kick velocity distribution} & Not applied                                                                                                                                                         & \begin{tabular}[c]{@{}c@{}}\cite{MandelMuller2020}\\ as recalibrated by\\ \cite{Disberg2026} \end{tabular}                                & \cite{Hobbs2005}                                                                                   \\ \hline
\textbf{Escape velocity used} & Not applied & 63\kms{} & 120\kms{}
\end{tabular}
\end{table*}

        We first assess the treatment of natal kicks in the two latest radio pulsar population syntheses presented in \autoref{previous-pop-simulations}: \cite{Ridley2010} and \cite{Titus2020}. Ours is described in \autoref{COMPAS:post-processing-params}. Kicks were only considered in R10,  where they used the kick velocity distribution of \citealt{Hobbs2005} (thought to be overestimated by about a factor of 2, \citealt{Disberg2025}) and an escape velocity twice as large as ours for the SMC. They made the same simplification as this work that the SMC is a sphere (with a similar radius), but attributed the pulsar birth positions to the centre only. They also randomly selected an emitting pulsar age up to 43\,Myr. Overall, they find that about two-thirds of pulsars are outside of the SMC and thus undetectable by surveys. While this fraction is nearly consistent with what we find for all NSs (42--60\,per cent depending on the model, this includes the dead NSs which are the oldest), it is much larger than the fraction we find for emitting pulsars (13--43\,per cent), and even more so than the survey-detectable sample (7--23\,per cent), which is younger (see \autoref{COMPAS:results:ppdot}). We thus only consider R10's counts before applying their escaped fraction. Our proportion of kicked-out pulsars (preferred model D3 dead/emitting/detectable: 57/40/20\,per cent) is not negligible, but it is ignored in \cite{Titus2020}, which means they may underestimate their underlying population by at least 20\,per cent in that regard.
        While this is a large fraction, it does not make up for the factors of about 10 or more between T20 and R10's total counts of emitting/dead pulsars and ours in \autoref{tab:radiopops}, which are a better match to the estimates of \cite{McConnell1991} that did not include radio luminosity laws (\autoref{previous-pop-simulations}). Indeed, T20 uses a SFH model that produces almost 4 times more stellar mass in the last 100\,Myr as our chosen SFH produces in the last 200\,Myr. For our second best choice (see previous section), SFH 4, which all four HMXB simulations presented in \autoref{previous-pop-simulations} use, it is 7 times more. The SFH model they chose, \cite{Antoniou2010}, is entirely based on \cite{Harris2004} for specific SMC regions of strong HMXB production (and thus NSs), but T20 extrapolated it to the whole Cloud.
        Our model matches the SNR-based SN rate of the SMC (\autoref{COMPAS:results:number-rate-ages-SFH}), while T20 and R10 overestimate it  by factors of 2--3 (\autoref{intro:birth:SNRs}).  On the other hand, we find that 4--17\,per cent of our pulsars are emitting depending on the model (16\,per cent for D3), which is 2--3 times lower than R10's estimate that did not employ SFH and had a fixed 43\,Myr emitting lifetime. T20 did not provide the number of non-emitting NSs.
        
        To understand these inconsistencies, we first inspect differences in T20's and our survey cuts. We find a few differences\footnote{The main ones being that T20 does not take into account beam losses for the Murriyang gain (\autoref{surveys}), and they use a large fixed duty cycle, both of which can increase detections (\autoref{COMPAS:post-processing-params}).}, but overall our M06 sensitivity curves match fairly well.
        We then look at differences in the treatment of the magnetic field. We found in \autoref{COMPAS:results:ppdot} that a larger decay timescale than ours (such as T20's 100\,Myr) is still compatible with our results, as the `Szary cut-off' prevents detections of pulsars with large ages that may undergo this effect. We also note that changes in our birth magnetic field distribution (such as between B2 and D2) did not cause such large changes in the simulated number of pulsars. About half of the pulsars simulated by both T20 and ourselves (emitting in our direction) have periods above 1\,s, but T20's distribution extends out to about 10\,s while ours is restricted to a maximum of about 2\,s. We suppose this is due to their larger birth magnetic field mean and spread as well as  our shorter decay timescale; however these long-period populations are undetectable in both simulations (for different reasons, see next paragraph) and their distribution does not matter.
        
        Since we believe such large factors cannot be explained there, we turn our attention to the luminosity distribution both papers use. The `too efficient' pulsar cut (from the newer \citealt{Szary2014} luminosity law we used) only removes 6\,per cent of all pulsars, most of which are near the death line. 
        We replace our luminosity law with T20's in the post-processing of D3 (also removing the efficiency cut) to test if the effect is large. The spin-down to luminosity relationship both T20 and R10 use \citep{FaucherGiguere2006} has been revised with the growing pulsar population \citep{Posselt2023}. It is a weak relationship with a large scatter which, like other recent works, we chose not to adopt (see \autoref{COMPAS:post-processing-params}). We first find that our luminosity distribution is centred around a value 10 times larger (but still largely below detectable, see \autoref{fig:survey-sensitivities}), with a similar scatter. Second, with the older luminosity law, we are able to reproduce T20's issue (see their Figure 2) that the known normal pulsars are anomalously bright compared to the simulated luminosity distribution; which we do not see in our simulations for the aforementioned reason. Further, the known pulsars used as a reference in T20 all had periods larger than about 250\,ms, and the spin-down dependence of \cite{FaucherGiguere2006} reduces their average luminosity. On the one hand, this  makes the young pulsars more easily detectable, unlike our detectable population bunching near the `Szary cut-off' (\autoref{fig:ppdot-simulated}), but this also means that there are not enough normal pulsars on the detectable $P$-$\dot{P}$ diagram (which T20 does not employ as a diagnostic) when we use the T20 luminosity. Overall, we obtain 2--3 times less pulsar detections by the radio surveys with the T20 luminosity. The different birth period prescriptions should not influence the final period distributions strongly.

        A related effect is T20's percentage of detectable pulsars in binaries is much larger than expected based on the known population. While our models have about the same fraction of emitting pulsars in binaries, we do not overestimate known systems. Indeed, their binary and single period distributions are different: they find that the binary pulsars do not have time to spin down before RLOF takes over. This is only important because of their (overestimated) period dependence for luminosity, which makes the binaries easier to detect. We do not find that our NSs in binaries have a different period distribution to the single ones, even when including dead NSs.

\section{Conclusion}
\label{conclusion}

Extreme transients linked to young and extremely magnetised neutron stars have been preferentially observed in distant SMC-like galaxies (\autoref{motivation}).
In this paper, we studied the whole neutron star population of the SMC, motivated by our TRAPUM radio survey of \citet{Carli2024a}, which doubled the number of known radio pulsars in the galaxy. We also took into account the SMC's known supernova remnants, HMXBs, and massive stars. We highlighted the peculiar properties of these populations in the SMC in  \autoref{properties}, compared to the MW and the LMC.
In \autoref{SMC-properties-impact-litreview}, we described the impact that the SMC's properties (interacting dwarf galaxy, low metallicity, recent high star formation rates) could have on these populations based on the literature and derived a set of open questions relative to neutron stars and rotation-powered pulsars in the SMC. We performed a population synthesis through rapid binary stellar evolution with \compas{} in \autoref{COMPAS} to find answers. 
In \autoref{COMPAS:results:comparison}, we show that our preferred model fixes the previous SMC radio pulsar population syntheses discrepancies in the literature:  they did not match the SMC's supernova rate, the known pulsars were too luminous compared to simulations, and  too many pulsars were expected to be found in binaries. This was resolved through using a newer luminosity law, \cite{Szary2014}. We now answer the questions from \autoref{questions} below.

\begin{enumerate}[leftmargin=0pt, start=1, label=(\roman*), itemindent=*, listparindent=\parindent]
    \item \textit{What is the NS formation rate of the SMC? Does it match the previous predictions and the SN rate based on SNRs? Are a top-heavy IMF or low metallicity required to reproduce it?} (\ref{intro:birth:SNRs}, \ref{intro:metallicity})
    
We find in our preferred model D3 that NSs are currently formed every 3--4 millennia in the SMC, which matches the supernova rate (\autoref{intro:birth:SNRs}) and resolves the previous overpredictions (\autoref{previous-pop-simulations}). The number of HMXBs we retrieve in model D3 also matches observations, which increases our confidence in the simulation (\autoref{COMPAS:results:binaries}), despite potential issues in emulating some of their properties. 
Both the (uncertain) star formation histories of \cite{Harris2004} and \cite{Rubele2015} result in credible models depending on the initial mass function chosen (\autoref{COMPAS:results:preferred-model}), while other parameters do not impact the rate strongly. However, in our preferred model, there are 12\,per cent more emitting pulsars than at MW metallicity (\autoref{COMPAS:results:metallicity}).

    \item \textit{What is the expected ratio of NS to BHs in the SMC? (\ref{intro:metallicity},\ref{intro:birth:SNRs})}
    
The ratio of NS to BH compact object remnants goes from 65/35\,per cent to 55/45\,per cent when varying the IMF to form heavier stars in our simulations, irrespective of metallicity. Both fractions, which originate from fully binary samples, are close to the expectation for a single star top-heavy IMF at low metallicity \citep{Heger2003}. While we do not find a significant fraction of DNSs, in our preferred model there are about 50 NSBH systems that contain an emitting pulsar in the SMC today, of which about a tenth contain an emitting pulsar (\autoref{COMPAS:results:preferred-model}). We predict the chance of future surveys to detect one in \autoref{future}.

    \item \textit{Which SF event were the SMC's radio pulsars formed in, now including the newly discovered sample?}  (\ref{intro:sf},\ref{intro:birth:SNRs}) and (iv) \textit{Are the radio pulsars in the SMC younger than in the MW, and is that due to star formation?} (\ref{properties:ages}, \ref{intro:sf})
    
Observationally, the Magellanic Cloud rotation-powered pulsars are younger than in the Milky Way (\autoref{properties:ages}): our simulations show that this is only due to an inability to detect low spin-down energy pulsars at this distance (\autoref{COMPAS:results:ppdot}). The young pulsars were formed in episodes of much stronger recent (15--45\,Myr) specific star formation compared to the MW, but the specific location of a burst of star formation does not influence the observed simulated radio pulsars' true ages (\autoref{COMPAS:results:number-rate-ages-SFH}). 

The next three questions relate to metallicity.
    \item \textit{Are pulsars in the SMC more rapidly spinning than in the MW like the stars are?} (\ref{intro:metallicity},\ref{intro:birth:magnetars})
    
Our simulations find a neutron star birth period distribution that is not different from the Milky Way's, as suggested from the low metallicity literature (\autoref{intro:metallicity}). However, due to NSs' rapid spin down at birth, this distribution is difficult to measure \citep[e.g.][]{Johnston2017}.

    \item \textit{Does it match expectations that we only know one pulsar in a binary that is not accretion-powered in the SMC?}  (\ref{intro:metallicity})
    
Yes: in all of our simulations (\autoref{COMPAS:results:binaries}), we find a number of detected binary pulsars consistent with one, and 45--60\,per cent of their companions are massive main sequence stars, like the known system \psrfortyfive{}. The next most likely companion is Carbon-Oxygen White Dwarfs (20--40\,per cent). In our preferred model D, 13--16\,per cent of (emitting or not) NSs in binaries have a BH companion. Overall, DNSs are very rare. This resolves previous overpredictions of pulsars in binaries in the SMC (\autoref{COMPAS:results:comparison}).

    \item \textit{Is any of the pulsar population originating from delayed SNe?} (\ref{intro:metallicity}, \ref{intro:birth:SNRs})
    
In our preferred model D, 13\,per cent of emitting pulsars have undergone delayed SNe (\autoref{COMPAS:results:metallicity}, more than 50\,Myr after stellar birth), which aligns with the observations of SMC SNRs that resulted from potentially delayed explosions. This fraction is reduced at the higher Milky Way metallicity.

    \item \textit{Can the known birth kicks imparted on the SMC pulsars be related to its metallicity?} (\ref{properties:kicks},\ref{intro:birth:kicks})
    
We find that about 20\,per cent of preferred model D3's emitting NSs have escaped the (simplified) SMC area. We do not see any metallicity effects or a preferred kick distribution in our simulations, though that of model B is slightly disfavoured.

    \item \textit{Are NSs in the SMC more magnetised?} (\ref{properties:Bfields},\ref{intro:birth:magnetars})
    
We are not able to strongly constrain the SMC radio pulsars' birth magnetic field or its decay, which are both consistent with Galactic prescriptions. While we do not simulate magnetars, we do not believe there is strong evidence to suggest the SMC hosts an anomalous number of them (\autoref{properties:Bfields}), despite exotic transients from SMC-like galaxies being linked to magnetars (\autoref{motivation}). Our simulations return very young pulsar populations formed in strong recent star formation episodes, from which magnetars may arise \citep{PardoAraujo2026}. Overall, the low metallicity effect relevant to magnetars in our simulations is an increase in the production of massive stars and NSs (12\,per cent more emitting pulsars than at MW metallicity, \autoref{COMPAS:results:metallicity}). Regardless of metallicity, there is an important fraction of stripped supernovae in our  binary sample, which are linked to magnetars (\autoref{COMPAS:results:binaries}, \autoref{motivation}).
\end{enumerate}

\subsection{Future}
\label{future}
Currently, there are only a few more LMC rotation-powered pulsars that have a spin-down measurement than in the SMC \citep[][Figure 5]{Prayag2026}. Indeed, a large fraction of the known LMC radio pulsars have not been timed, but recent advancements  in sensitive, large field of view instruments (such as Murriyang's cryogenic phased array feed \citealt{CryoPAF}) will enable their characterisation (Carli et al. in prep). This will allow a simulation of the LMC's population based on this work (Prayag et al. planned). 
The SMC's population will also be greatly augmented by the currently running MeerKAT UHF survey (Prayag et al., planned), which has already discovered 8 radio pulsars\footnote{\href{https://trapum.org/discoveries/}{https://trapum.org/discoveries/}}. According to our preferred model (\autoref{COMPAS:results:preferred-model}), this survey will discover 24--52 pulsars, of which 1--3 will be in binaries. Their most likely predicted companions based on our preferred model D3 are a main sequence star (46\,per cent chance), a COWD (32\,per cent chance), a black hole (13\,per cent chance), with other remnants making up the remaining 9\,per cent. Thus, if there are 3 discoveries, then the chance of discovering a pulsar-black hole system is 34\,per cent.
When there is a large enough sample of SMC rotation-powered pulsars, a correlation of pulsar and SFH locations may potentially help constrain the birth kicks and progenitors of the SMC's rotation-powered pulsars (like it was done for the HMXBs in \citep{Bodaghee2021} and SNRS in \citealt{Auchettl2019}), as well as the interstellar and intergalactic media \citep{Johnston2021}. Eventually, for example with potential SKA Observatory surveys, the sample of known Magellanic Cloud pulsars may become large enough for inference-based population synthesis methods \citep{PardoAraujo2025}, and to explore the older or recycled part of the population, which will constrain new areas of neutron star evolution. Improvements in population synthesis may allow the Magellanic Cloud magnetars to be included in simulations.

\section*{Acknowledgements}

We thank Marcus Lower, Alexander Heger,  Andrés Bañares Hernández, Justin Read, Simon Johnston, Mark Walker, Lucas Guillemot, Ilya Mandel, Jade Powell, Ryosuke Hirai, Vanessa Graber, Dorottya Szécsi, Leonardo Giani, and Andrés F. Vargas Sánchez for useful discussions.

We thank Giada Pastorelli and Leo Alberto Girardi for providing the Rubele SFH data.

JDT acknowledges funding by Fondazione Cariplo/Cassa Depositi e Prestiti (Grant 2023-2560, PI: Papitto).
The work of FC is supported by the Agence Nationale de la
Recherche through the project ANR-25-CE31-6485.

\section*{Data Availability}
The data underlying this article will be shared upon reasonable request to the TRAPUM collaboration.

\bibliographystyle{mnras}
\bibliography{references}

\clearpage
\newpage
\onecolumn
\section*{Appendix A: default COMPAS parameters used}
\label{appendix-params}

\lstdefinestyle{compasparams}{
  basicstyle=\ttfamily\small,
  backgroundcolor=\color{gray!15},
  frame=single,
  framerule=0.4pt,
  rulecolor=\color{gray!50},
  breaklines=true,
  breakatwhitespace=false,
  columns=fullflexible,
  keepspaces=true,
  xleftmargin=1em,
  xrightmargin=1em,
  framexleftmargin=0.5em,
  framexrightmargin=0.5em,
  aboveskip=6pt,
  belowskip=6pt,
}

\lstset{style=compasparams}
\begin{lstlisting}[language={}]  
LBV-mass-loss-prescription = `HURLEY_ADD'
OB-mass-loss-prescription = `VINK2021'
PISN-lower-limit = 60.000000
PISN-upper-limit = 135.000000
PPI-CO-Core-Shift-Hendriks = 0.000000
PPI-lower-limit = 35.000000
PPI-upper-limit = 60.000000
RSG-mass-loss-prescription = `DECIN2023'
USSN-kicks-override-mandel-muller = FALSE, DEFAULT_USED, BOOL
VMS-mass-loss-prescription = `SABHAHIT2023'
WR-mass-loss-prescription = `SANDERVINK2023'
add-options-to-sysparms = `GRID'
allow-non-stripped-ECSN = FALSE
allow-rlof-at-birth = TRUE
allow-touching-at-birth = FALSE
angular-momentum-conservation-during-circularisation = FALSE
black-hole-kicks-mode = `FALLBACK'
case-BB-stability-prescription = `ALWAYS_STABLE'
check-photon-tiring-limit = FALSE
chemically-homogeneous-evolution-mode = `PESSIMISTIC'
circularise-binary-during-mass-transfer = TRUE
common-envelope-allow-immediate-RLOF-post-CE-survive = FALSE
common-envelope-allow-main-sequence-survive = TRUE
common-envelope-allow-radiative-envelope-survive = FALSE
common-envelope-alpha = 1.000000
common-envelope-alpha-thermal = 1.000000
common-envelope-formalism = `ENERGY'
common-envelope-lambda = 0.100000
common-envelope-lambda-multiplier = 1.000000
common-envelope-lambda-nanjing-enhanced = TRUE
common-envelope-lambda-nanjing-interpolate-in-mass = TRUE
common-envelope-lambda-nanjing-interpolate-in-metallicity = TRUE
common-envelope-lambda-nanjing-use-rejuvenated-mass = FALSE
common-envelope-lambda-prescription = `LAMBDA_NANJING'
common-envelope-mass-accretion-constant = 0.000000
common-envelope-mass-accretion-max = 0.100000
common-envelope-mass-accretion-min = 0.040000
common-envelope-mass-accretion-prescription = `ZERO'
common-envelope-recombination-energy-density = 15000000000000.000000
common-envelope-second-stage-beta = 0.000000
common-envelope-second-stage-gamma-prescription = `ISOTROPIC'
common-envelope-slope-kruckow = -0.833333
convective-envelope-mass-threshold = 0.100000
convective-envelope-temperature-threshold = 5370.000000
cool-wind-mass-loss-multiplier = 1.000000
critical-mass-ratio-HG-degenerate-accretor = 0.210000
critical-mass-ratio-HG-non-degenerate-accretor = 0.250000
critical-mass-ratio-MS-high-mass-degenerate-accretor = 0.000000
critical-mass-ratio-MS-high-mass-non-degenerate-accretor = 0.625000
critical-mass-ratio-MS-low-mass-degenerate-accretor = 1.000000
critical-mass-ratio-MS-low-mass-non-degenerate-accretor = 1.440000
critical-mass-ratio-giant-degenerate-accretor = 0.870000
critical-mass-ratio-giant-non-degenerate-accretor = -1.000000
critical-mass-ratio-helium-HG-degenerate-accretor = 0.210000
critical-mass-ratio-helium-HG-non-degenerate-accretor = 0.250000
critical-mass-ratio-helium-MS-degenerate-accretor = 0.000000
critical-mass-ratio-helium-MS-non-degenerate-accretor = 0.000000
critical-mass-ratio-helium-giant-degenerate-accretor = 0.870000
critical-mass-ratio-helium-giant-non-degenerate-accretor = 1.280000
critical-mass-ratio-prescription = `NONE'
critical-mass-ratio-white-dwarf-degenerate-accretor = 1.600000
critical-mass-ratio-white-dwarf-non-degenerate-accretor = 0.000000
eccentricity = 0.000000
eccentricity-distribution = `ZERO'
eddington-accretion-factor = 1.000000
emit-gravitational-radiation = FALSE
enable-rotationally-enhanced-mass-loss = FALSE
enable-warnings = FALSE
enhance-CHE-lifetimes-luminosities = TRUE
envelope-state-prescription = `LEGACY'
evolve-double-white-dwarfs = FALSE
evolve-main-sequence-mergers = FALSE
evolve-pulsars = TRUE
evolve-unbound-systems = TRUE
expel-convective-envelope-above-luminosity-threshold = FALSE
fix-dimensionless-kick-magnitude = -1.000000
fp-error-mode = `OFF'
fryer-22-fmix = 0.500000
fryer-22-mcrit = 5.750000
fryer-supernova-engine = `DELAYED'
grid = `'
grid-lines-to-process = 9223372036854775807
grid-start-line = 0
hdf5-buffer-size = 1
hdf5-chunk-size = 100000
hmxr-binaries = FALSE
include-WD-binaries-as-DCO = FALSE
initial-mass = 5.000000
initial-mass-1 = 5.000000
initial-mass-2 = 5.000000
initial-mass-max = 150.000000,
initial-mass-min = 5.000000,
initial-mass-power = 0.000000
luminosity-to-mass-threshold = 4.200000
luminous-blue-variable-multiplier = 1.500000
main-sequence-core-mass-prescription = `MANDEL'
maltsev-fallback = 0.500000, DEFAULT_USED, DOUBLE (for runs using version 03.29.04)
maltsev-mode = 'BALANCED', DEFAULT_USED, STRING (for runs using version 03.29.04)
mass-change-fraction = 0.001000
mass-loss-prescription = `MERRITT2025'
mass-ratio = 1.000000
mass-ratio-distribution = `FLAT'
mass-ratio-max = 1.000000
mass-ratio-min = 0.010000
mass-transfer-angular-momentum-loss-prescription = `ISOTROPIC'
mass-transfer-jloss = 1.000000
mass-transfer-jloss-macleod-linear-fraction-degen = 0.500000
mass-transfer-jloss-macleod-linear-fraction-non-degen = 0.500000
mass-transfer-rejuvenation-prescription = `STARTRACK'
mass-transfer-thermal-limit-C = 10.000000
mass-transfer-thermal-limit-accretor-multiplier = `CFACTOR'
maximum-evolution-time = 14021.277794
maximum-mass-donor-nandez-ivanova = 2.000000
maximum-neutron-star-mass = 2.500000
maximum-number-timestep-iterations = 99999
mcbur1 = 1.600000
minimum-secondary-mass = 1.000000
mode = `BSE'
natal-kick-for-PPISN = FALSE, DEFAULT_USED, BOOL (for runs using version 03.29.04)
neutrino-mass-loss-BH-formation = `FIXED_MASS'
neutrino-mass-loss-BH-formation-value = 0.100000
neutron-star-accretion-efficiency-parameter = 1.000000
neutron-star-accretion-in-ce = `ZERO'
neutron-star-equation-of-state = `SSE'
orbital-period = 0.100000
orbital-period-distribution = `FLATINLOG'
overall-wind-mass-loss-multiplier = 1.000000
pair-instability-supernovae = TRUE
pulsar-minimum-magnetic-field = 8.000000
pulsational-pair-instability = TRUE
pulsational-pair-instability-prescription = `MARCHANT'
radial-change-fraction = 0.100000
remnant-mass-prescription = `MULLERMANDEL'
response-to-spin-up = `TRANSFER_TO_ORBIT'
retain-core-mass-during-caseA-mass-transfer = TRUE
revised-energy-formalism-nandez-ivanova = FALSE
rlof-printing = TRUE
rocket-kick-magnitude-1 = 0.000000
rocket-kick-magnitude-2 = 0.000000
rocket-kick-phi-1 = 0.000000
rocket-kick-phi-2 = 0.000000
rocket-kick-theta-1 = 0.000000
rocket-kick-theta-2 = 0.000000
rotational-frequency = 0.000000
rotational-frequency-1 = 0.000000
rotational-frequency-2 = 0.000000
rotational-velocity-distribution = `ZERO'
scale-CHE-mass-loss-with-surface-helium-abundance = TRUE
scale-terminal-wind-velocity-with-metallicity-power = 0.000000
semi-major-axis = 0.100000
semi-major-axis-distribution = `FLATINLOG'
semi-major-axis-max = 1000.000000
semi-major-axis-min = 0.010000
stellar-zeta-prescription = `SOBERMAN'
tides-prescription = `NONE'
timestep-multiplier = 1.000000
use-mass-loss = TRUE
use-mass-transfer = TRUE
wolf-rayet-multiplier = 1.000000
zeta-adiabatic-arbitrary = 10000.000000
zeta-main-sequence = 2.000000
zeta-radiative-envelope-giant = 6.500000
\end{lstlisting}

\bsp	
\label{lastpage}
\end{document}